\documentclass[aapm,mph,amsmath,amssymb,reprint]{revtex4-2}

\usepackage{graphicx}
\usepackage{dcolumn}
\usepackage{bm}

\usepackage{mathtools}

\makeatletter
\appdef\@floatboxreset{\linespread{1}\selectfont}
\@ifclasswith{revtex4-2}{preprint}{\def\table@hook{\footnotesize}}{}
\makeatother

\begin{document}

\title[Ion transport in a retarding field energy analyser]{ERIKA: Emulating Retarding-field-energy-analyser Ion Kinetic-transport in Argon-gas}

\author{Felipe Soberon}
 \email{felipe.soberon@gmail.com}
 \affiliation{Independent Researcher}

\date{29 December 2026}

\begin{abstract}
Retarding field energy analysers (RFEA) are used to measure the energy distribution of the ions impinging on an
electrode. The ion energy distribution function (IEDF) is derived from the first derivative of the collector current. In
this work a one-dimensional simulation is used to verify whether the derived IEDF represents the actual IEDF at the
electrode. Argon ions are followed across a radio-frequency plasma sheath and through the grids of an ideal RFEA,
including elastic and charge exchange collisions with the background gas, for pressures up to 10~Pa and radio-frequencies
from 2 to 27.12~MHz. The peaks of the derived IEDF appear at the same energies as in the actual IEDF. However, from
approximately 2~Pa the derived IEDF underestimates the low-energy part, mainly below approximately 50~eV, and this
is not corrected with a calibration of the total ion current. The error is caused by collisions inside the RFEA, and it
increases with the pressure and with the distance between the grids. The fraction of ions that is not lost by collisions
decreases exponentially with pressure, to 0.54 and 0.37 at 10~Pa for an RFEA with a length of 1.0 and 1.8~mm, respectively. The ion
space charge inside the RFEA is negligible at a plasma density of $10^{16}$~m$^{-3}$ at the sheath edge, and it becomes important between
$10^{17}$ and $10^{19}$~m$^{-3}$, depending on the sheath voltage and the distance between the grids.
\end{abstract}

\maketitle

\section{\label{Introduction}Introduction}

Ions acquire considerable kinetic energy as a result of the high voltage across the plasma sheath. In the manufacturing of semiconductor devices by plasma etching or plasma deposition, the energy of the ions impinging on a surface can influence the etch rate, the profile of the process, or the deposition rate. The ion energy distribution function (IEDF) at the surface is also valuable in other applications, such as space propulsion.

The IEDF at an electrode is determined by the transport of ions across the sheath, and it has been studied extensively~\cite{Kawamura1999}. In a radio-frequency sheath with few collisions, the IEDF has two peaks and their separation depends on the ratio of the ion transit time to the radio-frequency period. At higher pressure, collisions with the background gas create ions of low energy and additional peaks. Wild and Koidl explained these peaks by the combination of charge exchange collisions and the modulation of the sheath voltage~\cite{Wild1991}. May et al. simulated the transport of argon ions across the sheath with elastic and charge exchange collisions, in agreement with a measured distribution~\cite{May1992}.

Retarding field energy analysers (RFEA) are commonly employed to measure the IEDF. An RFEA can be designed as an array of thin grids tightly packed together, with a series of voltages applied to these grids. The primary purpose of this configuration is to select ions based on their energy and to eliminate the detection of electrons originating from the plasma discharge or secondary electrons emitted by the RFEA following ion impact. The IEDF is not measured directly. It is derived from the first derivative of the ion current at the collector with respect to the voltage of the discriminating grid~\cite{Hutchinson2002}. B{\"o}hm and Perrin discussed the design of a four-grid RFEA and the problems caused by a poor design~\cite{Bohm1993}. Early devices required differential pumping to avoid collisions inside the RFEA. Compact devices, approximately 1~mm deep, do not require it and can be placed directly on a radio-frequency biased electrode~\cite{Gahan2008,Gahan2012}.

The operational range of RFEA devices is limited by several factors, including background gas pressure, fast electrons from the plasma, secondary electrons emitted within the RFEA, ionization occurring inside the RFEA, the distance between RFEA grids, and field distortion within the RFEA caused by space charge. Some of these factors have been studied individually. Baloniak et al.~\cite{Baloniak2010} and Denieffe et al.~\cite{Denieffe2011} calibrated the ion current to the collector, accounting for the transparency of the grids and for the ions lost by collisions inside the RFEA. Van de Ven et al.~\cite{vandeVen2018} simulated the ion trajectories through the grids to determine the effect of the grid geometry on the transmission, without collisions. Ochiai et al.~\cite{Ochiai2020} measured a reduction of the collector current due to space charge above a threshold in the plasma density between 1 and $3 \times 10^{17}$~m$^{-3}$.

Most of these studies are concerned with the ion current that reaches the collector, or with collisionless conditions. The effect of collisions inside the RFEA on the shape of the derived IEDF is less clear. Baloniak et al.~\cite{Baloniak2010} argued that collisions reduce the ion current but do not falsify the measurement of the ion energies. The ion velocity distributions they present were measured at 1~Pa with a thin sheath, where few ions of low energy are expected, and the effect at higher pressure was outside the scope of their work. In contrast, Bogdanova et al.~\cite{Bogdanova2021} suggested that collisions inside the RFEA may explain the differences between their measured and calculated IEDFs at low energy. They expected the distortion to be greater for ions of low energy, and noted that it is difficult to account for. In an experiment it is difficult to separate this effect, because the IEDF at the entrance of the RFEA is not known independently.

It is generally accepted that the first derivative of the collector current represents the IEDF at the electrode. The motivation of this work is to verify this assumption instead of taking it for granted, and to find the conditions in which it is no longer valid. The same applies to other aspects of the RFEA: the distance between the grids, the transparency of the grids, and the space charge of the ions inside the RFEA. A simulation allows us to follow the ions in the sheath and between the grids, where they cannot be observed in an experiment, and both distributions are known: the IEDF at the entrance of the RFEA and the IEDF derived from the collector current. To our knowledge, a comparison of the two that includes collisions both in the sheath and inside the RFEA has not been reported.

Here we report a one-dimensional model of the transport of argon ions across a plasma sheath and through an RFEA. The ions are followed from the sheath edge to the collector, with elastic and charge exchange collisions along the whole trajectory. The measurement is reproduced in the same way as in an experiment: the voltage of the discriminating grid is swept, the ions at the collector are counted, and the IEDF is derived from the first derivative. The derived IEDF is then compared with the energy distribution of the ions as they enter the RFEA. This allows us to determine in which conditions the RFEA represents the actual IEDF, and to identify the collisions that cause the differences. The comparison is made for pressures up to 10~Pa, for radio-frequencies from 2 to 27.12~MHz, and for two different distances between the grids. The model is also used to estimate the plasma density at which the space charge inside the RFEA becomes important, and the fraction of ions lost by collisions as a function of pressure.

The RFEA in the model is ideal: the grids have no thickness, and their transparency is the same for all ions. The effects reported here are therefore present even in an ideal device. The purpose of the sheath model is to deliver ions to the RFEA with a realistic energy distribution. Analytical solutions of the sheath are used for this~\cite{Lieberman1988,Lieberman1989,Lieberman2005}, and the sheath is not solved self-consistently with the plasma. This is not essential for the comparison, because both the IEDF at the entrance and the derived IEDF result from the same ions entering the RFEA.

The paper is organized as follows. Section~\ref{Simulation} describes the model: the electric field in the sheath and in the RFEA, the integration of the ion trajectories, and the collisions with the background gas. Section~\ref{Results} presents the results. The derived IEDF is compared with the IEDF at the entrance of the RFEA in subsection~\ref{sec:IEDF}, the space charge is discussed in subsection~\ref{sec:SpaceCharge}, and the effect of the pressure on the transparency of the RFEA in subsection~\ref{sec:PressureTransparency}. The conclusions are given in section~\ref{Conclusion}.

\section{\label{Simulation}Simulation description}
In this section we provide details of the model. Subsection \ref{SpacePotentialAndField} describes how the space potential and electric field are calculated in the plasma sheath and in the RFEA region. Subsection \ref{IonTrajectory} describes the method to integrate the ion trajectories under the effect of the fields described in subsection \ref{SpacePotentialAndField}. Subsection \ref{IonCollision} describes the method to simulate ion collisions with the background gas.

\subsection{\label{SpacePotentialAndField}Space potential and electric field}
The space potential and electric field are calculated in two regions: the RFEA region, and the plasma sheath. The model is one-dimensional; therefore, only the space potential and electric field in the $z$ axis are calculated in these regions. In this geometry, the RFEA is located at $z \leq 0$ and its extension in the negative direction of the $z$ axis depends on the distances between the grids and the collector; see subsection \ref{RFEA}. The plasma sheath starts at $z=0$ and extends to the plasma, which is located at some $z_\text{plasma} > 0$. The location of the sheath edge depends on the plasma sheath model and is further described in subsection \ref{SheathModel}.

\subsubsection{\label{RFEA}Retarding field energy analyser}
The RFEA modelled includes four grids and a collector plate~\cite{Baloniak2010}. The last three grids and the collector have the functions described by Hutchinson~\cite{Hutchinson2002}. The grids and the collector are identified as G$_0$, G$_1$, G$_2$, G$_3$, C. The first grid, G$_0$, faces the plasma and is at the same potential as the electrode that bounds the plasma discharge. In this model, the voltage of G$_0$ is set to zero. The second grid, G$_1$, is typically biased negative with respect to G$_0$ to repel electrons from the plasma discharge. The model does not include electrons; however, this grid is included to simulate the electric field that affects the motion of ions between G$_0$ and G$_1$. The third grid, G$_2$, is used to discriminate ions by setting the voltage of G$_2$ positive relative to G$_0$. The voltage of G$_2$ is typically swept from zero to a large voltage to limit the ion current to the collector and generate the RFEA characteristic current-voltage curve. The fourth grid, G$_3$, is used to repel secondary electrons that may be emitted by the collector due to ion impact. This grid is usually biased slightly negative relative to the voltage applied to the collector. Again, the model does not include electrons; however, this grid is included to simulate the electric field between G$_3$ and the collector that affects the ion trajectories. Finally, the last electrode in the RFEA is the collector, C, which is biased somewhat negative relative to the first grid, G$_0$.

The model assumes that the grids have zero thickness. This differs from actual RFEA devices, where the grids are usually 40~$\mu$m thick, although thinner grids of 4~$\mu$m have also been reported~\cite{Denieffe2011}. The electric field is also assumed to be uniform between the grids. Consequently, the model neglects the lensing effects of the grid openings~\cite{vandeVen2018}. The distances between the grids and the collector are defined in the model as multiples of 100~$\mu$m. In actual RFEA devices the grids are physically separated by insulators, for instance sheets of mica~\cite{Baloniak2010} with a thickness of 100~$\mu$m. The arrangement of grids and spacers is known as the RFEA stack. For instance, an arrangement with two spacers between G$_0$ and G$_1$, three spacers between G$_1$ and G$_2$, three spacers between G$_2$ and G$_3$, and two spacers between G$_3$ and the collector C is referred to as a 2332 stack. Two stacks are used in this work, 2332 and 2772, with a total length of 1.0~mm and 1.8~mm, respectively.

Besides lensing effects, not included in this model, actual grids are not entirely transparent and a fraction of ions moving through the RFEA are collected by the grids. The transparency of the grids depends on the ion energy and may vary due to the lensing effect. The model presented here does not simulate these effects, but it includes a simple transparency factor, which is the probability that an ion passes a grid. The transparency is the same for all grids and does not depend on the ion energy.

The space potential between grids is calculated by linear interpolation. Similarly, the electric field between grids is calculated as the potential difference between each grid pair divided by the distance. Figure~\ref{fig:DCpotentialField} shows the space potential and electric field in the RFEA for grid voltage settings G$_0=0$~V, G$_1=-60$~V, G$_2=250$~V, G$_3=-70$~V, and C~$=-60$~V. The locations of the grids and collector are indicated with vertical dashed lines.

\subsubsection{\label{SheathModel}Sheath model}
The space potential and electric field in the sheath region of the plasma are determined from the Child law sheath model for a direct-current (DC) sheath~\cite{Lieberman2005}, and from the analytical solution of a capacitive radio-frequency sheath for an alternating-current (AC) sheath~\cite{Lieberman1988,Lieberman1989}. The Child law solution is collisionless and therefore not valid when the background pressure of neutral argon is high. RFEAs are most useful in low-pressure plasmas, where the ion energy gain is not impeded by frequent collisions, and the simulations are limited to a maximum pressure of 10~Pa (75~mTorr, 100~$\mu$bar). The capacitive radio-frequency solution has been reported for a collisionless regime~\cite{Lieberman1988} and a collisional regime~\cite{Lieberman1989} and the latter is used in this work, except at 0~Pa, because it accounts for the pressure. The formulae for both regimes are summarized here as they only differ by a couple of scaling parameters.

\subsubsection{Collisionless DC sheath}

For the DC case, the Child law sheath size is given by
\begin{equation}
s_\text{Child law} = \frac{\sqrt{2}}{3} \lambda_D \left( \frac{2 V_0}{T_e} \right)^{3/4},
\end{equation}
where $\lambda_D$ is the Debye length
\begin{equation}
\lambda_D = \sqrt{ \frac{\epsilon_0 T_e}{e n_s} },
\end{equation}
where $T_e$ is the electron temperature (in eV), $\epsilon_0$ is vacuum permittivity (in F/m), $e$ is the basic electric charge (in C), and $n_s$ is the plasma density at the sheath edge (in m$^{-3}$).

The voltage in the Child law sheath is given by
\begin{equation}
V_\text{Child law}(z) = V_0 \left( 1 -  \left( 1 -\frac{z}{s_\text{Child law}} \right)^{4/3} \right),
\end{equation}
where the position variable, $z$, is given in metres, and where $V_0$ is the voltage of the sheath edge relative to the bounding electrode at $z=0$. The voltage is null at $z=0$ and $V_0$ at $z=s_\text{Child law}$. The plasma potential is positive relative to the electrode; therefore, $V_0$ is positive.

The electric field (in V/m) is given by
\begin{equation}
E_\text{Child law}(z) = -\frac{4}{3} \frac{V_0}{s_\text{Child law}} \left( 1 - \frac{z}{s_\text{Child law}}  \right)^{1/3}
\end{equation}
Note the field is null at $z=s_\text{Child law}$ and negative otherwise in the sheath region.

\begin{figure}[htbp]
\centering
\includegraphics[width=0.45\textwidth]{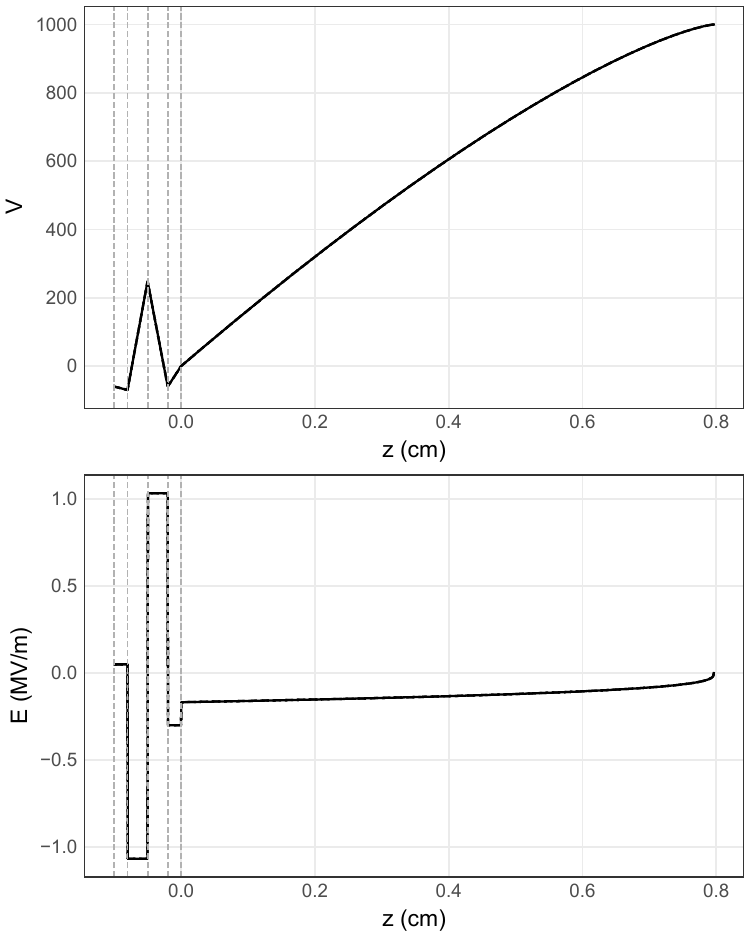}
\caption{Space potential across a plasma sheath and RFEA stack (top) and corresponding electric field (bottom) for a DC plasma sheath with a voltage across the sheath of 1000~V. The sheath edge is at $z=0.8$~cm. The RFEA is located at $z\le0$; with the plasma-facing grid (G$_0$) at $z=0$. The locations of the RFEA grids and collector are indicated by vertical dashed lines.}
\label{fig:DCpotentialField}
\end{figure}

Figure~\ref{fig:DCpotentialField} shows the space potential and electric field for the DC sheath solution with a voltage across the sheath of 1000~V, a plasma density $n_s = 10^{16}$~m$^{-3}$ and an electron temperature $T_e=3$~eV. Note that even for a small voltage at the discriminating grid G$_2$ (relative to the plasma potential) the electric fields within the RFEA are much higher than the electric field across the sheath due to the proximity between grids; i.e., ions experience substantially higher forces within the RFEA.

\subsubsection{Collisionless AC sheath}

The AC collisionless sheath is modelled after the inhomogeneous radio-frequency capacitively coupled sheath solution of Lieberman~\cite{Lieberman1988}.

The plasma parameters input to the model include the discharge radio-frequency ($f$, $T=1/f$, $\omega = 2 \pi f$), the electron temperature ($T_e$), and the maximum voltage across the sheath, i.e., the peak-to-peak voltage ($V_0$).

The following parameters are defined in the analytical solution, $s_0$ given by
\begin{equation}
s_0 = \frac{J}{e n_s \omega}
\end{equation}
The $H$ parameter for the collisionless regime is given by
\begin{equation}
H = \frac1{\pi} \frac{s_0^2}{\lambda_D^2}
\end{equation}

Two additional parameters are required, the plasma density at the sheath edge ($n_s$), and the total plasma discharge current density amplitude ($J$, mainly displacement current in the sheaths and conduction current in the plasma bulk). However, specifying one combined with the other parameters determines the other one.

For instance, given the density $n_s$, the current density amplitude $J$ is given by
\begin{equation}
J = \frac{2 \omega}{5} \sqrt{\frac25} \sqrt{e n_s \epsilon_0} \sqrt{ \sqrt{3 T_e} \sqrt{192 T_e + 125 V_0} -24 T_e    }
\end{equation}

Or, alternatively, given the current density amplitude $J$, the density $n_s$ is given by
\begin{equation}
n_s = \frac{125 J^2}{ 8 e \sqrt{T_e} \epsilon_0 \omega^2 (\sqrt{3}\sqrt{192 T_e + 125 V_0}-24 \sqrt{T_e})  }
\end{equation}

Once all the parameters are determined, the sheath edge (where the electron density changes in a step-like transition from matching the ion density to zero) can be calculated as follows,
\begin{eqnarray}\label{eq:CollisionlessSheathEdge}
x(\phi) &=& s_0 ( 1 - \cos(\phi) + \frac{H}{8} \{ \frac32 \sin(\phi)  + \frac{11}{18} \sin(3 \phi) \nonumber \\
        & & - 3 \phi \cos(\phi)  - \frac13 \phi \cos(3 \phi)  \} )
\end{eqnarray}
The value of $x(\phi)$ is limited to $\phi$ in the range from 0 ($t=0$) to $\pi$ ($t=T/2$). The position of the sheath edge at $t=0$ ($\phi = 0$) is $x=0$ and its position at $t=T/2$  is $x(\pi) = s_m$. The sheath edge position at any time, $s(t)$, is
\begin{eqnarray}
s(t)    &=& x(|\omega \tau(t)|) \\
\tau(t) &=& \text{remainder}\left(t+\frac{T}{2},T\right) - \frac{T}{2}
\end{eqnarray}

Note that the sheath edge position ($s(t)$) varies through the radio-frequency cycle, from collapsing when the voltage across the sheath drops to its minimum to full expansion when the voltage is maximum. The function $x(\phi)$ in Lieberman's model measures the position of the sheath edge from the plasma bulk position at $x=0$ to the electrode at $x=s_m$. In this work, the space dimension $z$ is measured using the position of the electrode as a reference. Therefore, $z = s_m - x$, where $z=0$ is the electrode position, and $z=s_m$ is the plasma bulk position.

Noting the space dimension change and using the equations above the electric field is obtained using equation (28) of Lieberman (1988)~\cite{Lieberman1988}.
\begin{equation}
E(z,t) = -\frac{J}{\epsilon_0 \omega} \left \{ \cos(\omega t) - \cos(\phi(s_m - z)) \right \},
\end{equation}
if $s(t)<s_m-z$, otherwise the electric field is zero. Note that the function $\phi(x)$ is the inverse of the sheath edge position $x(\phi)$, and that it does not have an analytical solution. Instead it is solved numerically. Pairs $(x(\phi), \phi)$ are calculated for $\phi$ from 0 to $\pi$ in steps of $\pi/64$, and the value of $\phi$ for a given $x$ is determined by linear interpolation of the two nearest pairs.

Finally, the space potential for the capacitive radio-frequency sheath is given by the integral
\begin{equation}
V(z,t) = -\int_{0}^{z} E(\xi, t) d\xi,
\end{equation}
with $z$ in the range from $z=0$ to $z=s_m$. The voltage is numerically integrated using the trapezoidal integration method.

\subsubsection{Collisional AC sheath}

The AC collisional sheath is modelled after the inhomogeneous radio-frequency capacitively coupled sheath solution of Lieberman~\cite{Lieberman1989}.

The plasma parameters input to the model include the discharge radio-frequency ($f$, $T=1/f$, $\omega = 2 \pi f$), the electron temperature ($T_e$),  the maximum voltage across the sheath, i.e., the peak-to-peak voltage ($V_0$), and the background gas pressure ($p$).

The following parameters are defined in the analytical solution, $s_0$ given by (note this is the same as for the collisionless solution)
\begin{equation}
s_0 = \frac{J}{e n_s \omega}
\end{equation}
The $H$ parameter for the collisional solution is given by
\begin{equation}
H = \sqrt{  \frac{2 \lambda_\text{i} s_0}{\pi^2 \lambda_D^2}  }
\end{equation}

The background gas pressure is used to estimate $\lambda_\text{i}$ the ion mean free path (in m). This parameter is estimated for argon gas by~\cite{Lieberman1989}
\begin{equation}\label{eq:lambda_i}
\lambda_\text{i} = (30 p /0.13332237)^{-1},
\end{equation}
with $p$ the background gas pressure in Pa. The ion mean free path is assumed to be constant, i.e., independent of the ion energy, for the purpose of the sheath solution~\cite{Lieberman1989}. All parameters kept equal, the effect of ion collisions in the sheath is to reduce the size of the plasma sheath~\cite{Lieberman1989}.

Two additional parameters are required, the plasma density at the sheath edge ($n_s$), and the total plasma discharge current density amplitude ($J$, mainly displacement current in the sheaths and conduction current in the plasma bulk). However, specifying one combined with the other parameters determines the other one.

For instance, given the density $n_s$, the current density amplitude $J$ is given by
\begin{equation}
J = 0.953845 \omega \left( \frac{ {n_s}^2 e^2 T_e {V_0}^2 {\epsilon_0}^3 }{\lambda_\text{i}}  \right)^{1/5}
\end{equation}

Or, alternatively, given the current density amplitude $J$, the density $n_s$ is given by
\begin{equation}
n_s = \frac{1.125395 J^2 }{e V_0 \epsilon_0 \omega^2} \sqrt{\frac{J \lambda_\text{i} }{ T_e \epsilon_0 \omega } }
\end{equation}

Once all the parameters are determined, the sheath edge (where the electron density changes in a step-like transition from matching the ion density to zero) can be calculated for the collisional case. The sheath edge has to be solved numerically as follows (equation (14) in Lieberman (1989)~\cite{Lieberman1989}),
\begin{equation}\label{eq:CollisionalSheathEdge}
x(\phi) = s_0  H \int_0^{\phi} (\sin \zeta - \zeta \cos \zeta)^{1/2} \sin \zeta d \zeta
\end{equation}
This function is numerically integrated using a trapezoidal method.

Similar to the collisionless case, in the collisional solution the value of $x(\phi)$ is limited to $\phi$ in the range from 0 ($t=0$) to $\pi$ ($t=T/2$). The position of the sheath edge at $t=0$ ($\phi = 0$) is $x=0$ and its position at $t=T/2$  is $x(\pi) = s_m$. And again, the sheath edge position at any time, $s(t)$, is
\begin{eqnarray}
s(t)    &=& x(|\omega \tau(t)|) \\
\tau(t) &=& \text{remainder}\left(t+\frac{T}{2},T\right) - \frac{T}{2}
\end{eqnarray}

Also, the function $x(\phi)$ in Lieberman's model measures the position of the sheath edge from the plasma bulk position at $x=0$ to the electrode at $x=s_m$. In this work, the space dimension $z$ is measured using the position of the electrode as a reference. Therefore, $z = s_m - x$, where $z=0$ is the electrode position, and $z=s_m$ is the plasma bulk position.

\begin{figure}[htbp]
\centering
\includegraphics[width=0.45\textwidth]{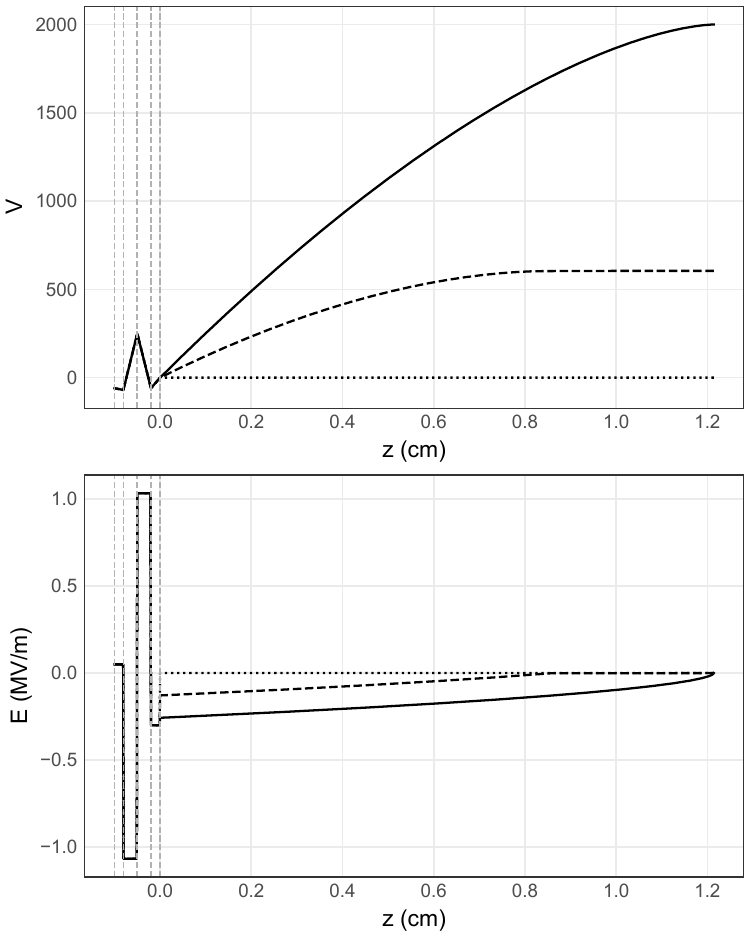}
\caption{Space potential across a plasma sheath and RFEA stack (top) and corresponding electric field (bottom) for the AC collisional sheath solution at 0.5~Pa with a maximum voltage across the sheath of $2000$~V. Potential and field curves are shown for time $t=0$ (solid), $T/4$ (dashed), and $T/2$ (dotted). The sheath is fully expanded at $t=0$, at $z \simeq 1.2$~cm.}
\label{fig:ACpotentialField}
\end{figure}

The space potential and electric field for the AC sheath solution, with set pressure 0.5~Pa, are shown in Figure~\ref{fig:ACpotentialField}. The curves plotted show both results at times 0, $T/4$ and $T/2$. Note that at $T/2$ the voltage across the sheath is null and there is no electric field acting on the ions. This modulation affects the ion motion; this is illustrated in the next subsection.

\subsection{\label{IonTrajectory}Ion trajectory integration}
The ion trajectories under the force of the electric field in the sheath region and the RFEA region are integrated with a time step of $dt=100$~ps. In every step the electric field at the position of the ion is taken as constant and the position and velocity are advanced with the equations of uniformly accelerated motion. The electric field is discontinuous at the grids. Therefore, when an ion reaches a grid within a time step, the step is split at the grid and the remaining time is integrated with the field on the other side of the grid. The transparency factor is applied every time an ion crosses a grid, in either direction. The starting position for every ion is the sheath edge, $z=s_\text{Child law}$ for the DC case, and the position of the fully expanded sheath in the AC case ($z=s_m$). All ions start with velocity equal to the Bohm velocity in the direction of the bounding electrode.
\begin{equation}
v_z = - v_\text{Bohm} = -\sqrt{\frac{e T_e}{M_\text{Ar}}},
\end{equation}
where $M_\text{Ar}$ is the mass of the argon atom/ion.

The ion current density at the sheath edge is therefore
\begin{equation}
\Gamma_0 = e n_s v_\text{Bohm}
\end{equation}

\begin{figure}[htbp]
\centering
\includegraphics[width=0.45\textwidth]{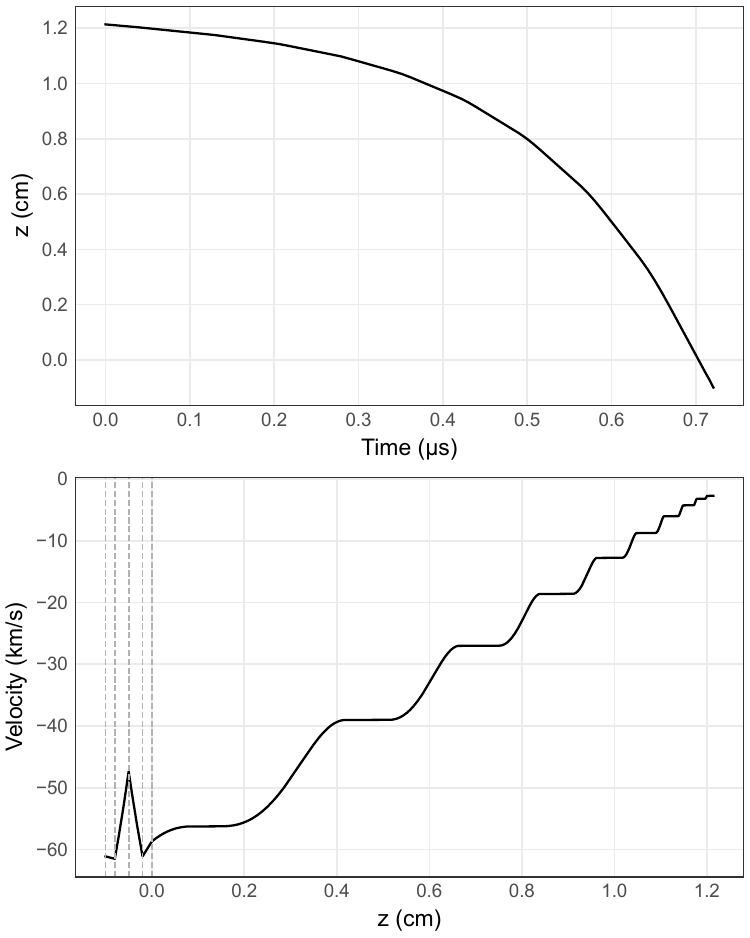}
\caption{Collisionless sample trajectory of an argon ion from the sheath edge, through the plasma sheath and the RFEA for the AC sheath case of Figure~\ref{fig:ACpotentialField}. The top plot shows the position of the ion along the $z$ axis as a function of time and the bottom plot shows the velocity of the ion along the $z$ axis as a function of its position. }
\label{fig:CollisionlessACtrajectory}
\end{figure}

Figure~\ref{fig:CollisionlessACtrajectory} shows a sample collisionless ion trajectory under the effect of the AC field of Figure~\ref{fig:ACpotentialField}. Note the step increments in velocity corresponding to the modulation of the electric field in the sheath. Once in the RFEA region, the ion accelerates and decelerates according to the grid potentials. The ion in this case has enough energy to reach the collector.

\subsection{\label{IonCollision}Collisions of ions with background gas}
\begin{figure}[htbp]
\centering
\includegraphics[width=0.45\textwidth]{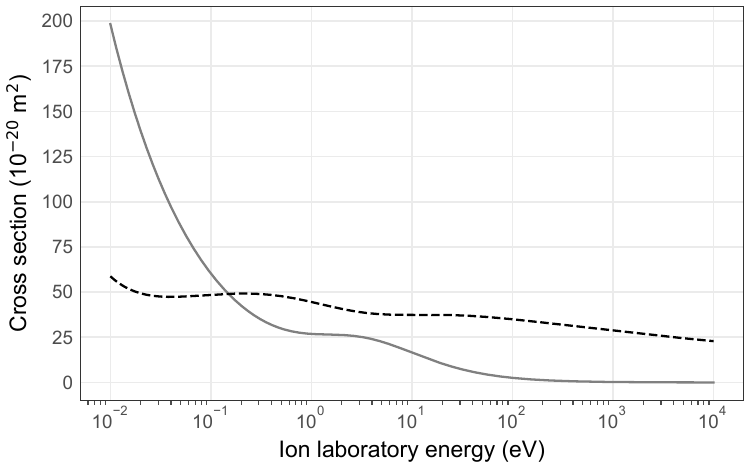}
\caption{Cross sections for elastic (grey curve) and charge exchange collisions (dashed curve) for argon ion collisions with the background gas~\cite{Phelps1994}, as a function of the ion energy in the laboratory frame.}
\label{fig:CrossSectionsArgon}
\end{figure}

Ion collisions are modelled using cross sections for two types of collisions:
\begin{eqnarray}
\text{Ar}^+ + \text{Ar} &\rightarrow& \text{Ar}^+ + \text{Ar} \quad \text{(elastic)} \\
\text{Ar}^+ + \text{Ar} &\rightarrow& \text{Ar} + \text{Ar}^+ \quad \text{(charge exchange)}
\end{eqnarray}
The cross sections for these two processes can be found in the LXCat database~\cite{LXCat}. The set for Ar ions was reported by Phelps~\cite{Phelps1994}. In the present simulation, the isotropic collision cross section data set is used to model elastic collisions, and the backscattering collision cross section data is used to model charge exchange collisions. Except at very low energies, the charge exchange collision cross section is larger than the elastic collision cross section and therefore is the predominant collision process between argon ions and background gas (Figure~\ref{fig:CrossSectionsArgon}). In the centre-of-mass frame the elastic collisions of this data set are isotropic, and the charge exchange collisions are equivalent to backscattering~\cite{Phelps1994}.

The cross sections are calculated with the formulae given by Phelps~\cite{Phelps1994}
\begin{eqnarray}
\sigma_\text{m} &=& \frac{1.15 \times 10^{-18}}{\varepsilon^{0.1}} \left( 1 + \frac{0.015}{\varepsilon} \right)^{0.6} \\
\sigma_\text{el} &=& \frac{2 \times 10^{-19}}{\varepsilon^{0.5} (1+\varepsilon)} + \frac{3 \times 10^{-19} \varepsilon}{(1+\varepsilon/3)^{2}} \\
\sigma_\text{cx} &=& \frac{\sigma_\text{m} - \sigma_\text{el}}{2},
\end{eqnarray}
where $\sigma_\text{m}$ is the momentum transfer cross section, all cross sections are in m$^2$, and $\varepsilon$ is the energy of the ion in the laboratory frame, in eV, for a neutral at rest. The exponent 2 in $\sigma_\text{el}$ is the value suggested by Phelps for Monte Carlo simulations.

The model assumes that the predominant ion species in the plasma discharge is Ar$^+$. It has been reported that doubly charged ions, i.e., Ar$^{++}$, have a smaller cross section than the singly charged ions and therefore have an average energy closer to the maximum potential energy across the sheath~\cite{Davis1963}. Hence, the ion energy distribution in a highly ionized plasma would differ from those distributions reported here.

The probability of a collision at every time step is given by
\begin{eqnarray}
P_{\text{col}} &=& 1 - e^{-\nu(\varepsilon) dt}  \\
\nu(\varepsilon) &=& n_g \sigma(\varepsilon) g,
\end{eqnarray}
where $\nu(\varepsilon)$ is the collision rate (s$^{-1}$), $n_g$ is the density of the background gas, $\sigma(\varepsilon) = \sigma_{\text{el}}(\varepsilon) + \sigma_{\text{cx}}(\varepsilon)$ is the total cross section, and $g$ is the magnitude of the velocity of the argon ion relative to a neutral argon atom. The velocity of the neutral is drawn at random from a Maxwellian distribution at 300~K, and the cross sections are evaluated at $\varepsilon = M_\text{Ar} g^2 / (2 e)$. A random number is generated every time step and if it is smaller than the probability of a collision then the ion velocity is modified according to one of the two processes. To determine which process to apply a second random number is generated and compared to
\begin{equation}
P_{\text{el}} = \frac{\sigma_{\text{el}}(\varepsilon)}{\sigma_{\text{el}}(\varepsilon) + \sigma_{\text{cx}}(\varepsilon)}
\end{equation}
If the random number is smaller than $P_{\text{el}}$ then the collision is taken as elastic, otherwise it is a charge exchange collision.

The elastic collision is isotropic in the centre-of-mass frame. The ion and the neutral have the same mass; therefore, the velocity of the ion after the collision is
\begin{equation}
\mathbf{v}' = \frac{\mathbf{v} + \mathbf{v}_\text{n}}{2} + \frac{g}{2} \hat{\mathbf{u}},
\end{equation}
where $\mathbf{v}$ and $\mathbf{v}_\text{n}$ are the velocities of the ion and the neutral before the collision, and $\hat{\mathbf{u}}$ is a unit vector in a random direction, distributed uniformly over the sphere. For a neutral at rest, the ion is scattered in the laboratory frame by an angle between 0 and $\pi/2$ and loses on average half of its energy.

A charge exchange collision does not require a head-on collision. When the ion passes close enough to a neutral atom, an electron can transfer from the atom to the ion. The fast ion continues as a fast neutral, with almost no change in its velocity, and the atom becomes a slow ion with its thermal velocity~\cite{Lieberman2005}. As both particles are argon, this is equivalent to the backscattering described above~\cite{Phelps1994}. In the model the ion therefore takes the velocity of the neutral, $\mathbf{v}' = \mathbf{v}_\text{n}$.

\begin{figure}[htbp]
\centering
\includegraphics[width=0.45\textwidth]{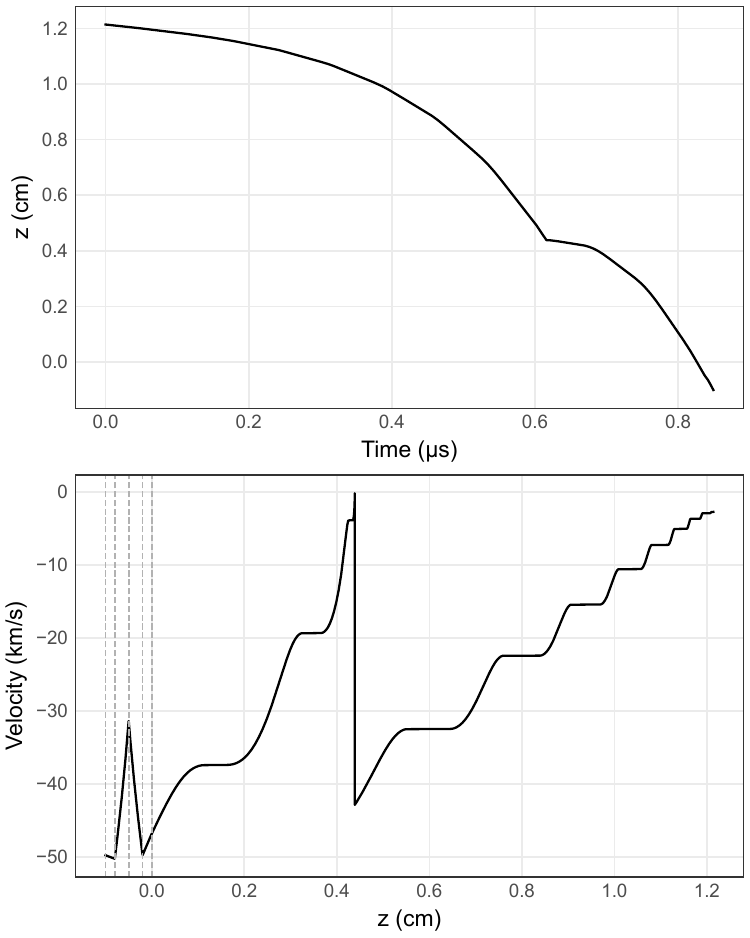}
\caption{Sample trajectory of an argon ion including a collision event. The sheath is AC driven and the potential and field are those shown in Figure~\ref{fig:ACpotentialField}.}
\label{fig:CollisionACtrajectory}
\end{figure}

Figure~\ref{fig:CollisionACtrajectory} shows the trajectory of an ion in an AC field (Figure~\ref{fig:ACpotentialField}) with a collision event (charge exchange). The effect of the collision is the loss of the energy gained by the ion from the sheath edge up to the position of the collision event. These collisions combined with the AC modulation of the sheath lead to a complex ion energy distribution with multiple-peak structure~\cite{Wild1991}.

The cross sections and the description of the collisions given above are an approximation, and the energy distributions, the ion phase space and the collisional transparency depend on them. The numerical values presented in the next section are therefore estimates for argon, while the trends and the mechanisms that cause them are expected to be more general.

\section{\label{Results}Results and discussion}
The results are presented in three parts. First, the IEDF derived from the collector current is compared with the IEDF at the bounding electrode, i.e., at G$_0$, as a function of the pressure and the radio-frequency. The IEDF at G$_0$ is the actual IEDF of the ions that enter the RFEA. The comparison is made for two different distances between the grids, and the effect of the grid transparency is discussed. Second, the ion space charge inside the RFEA is calculated, together with the plasma density at which it affects the measurement. Finally, the loss of ions by collisions inside the RFEA is given as a function of the pressure.

\subsection{\label{sec:IEDF}Ion energy distribution profile}
The derived ion energy distribution function is first compared with the actual energy distribution recorded at G$_0$ for various pressures. The RFEA configuration is as follows: 2332 stack, G$_1=-60$~V, G$_3=-70$~V, C~$=-60$~V, grid transparency 50~\%, which is a typical value~\cite{Gahan2008}. The AC sheath is used with a maximum voltage across the sheath of $V_0=2000$~V, a radio-frequency of 13.56~MHz, a plasma density of $10^{16}$~m$^{-3}$, and an electron temperature of 3~eV. The pressures are 0.5, 1, 2, 5, 7.5 and 10~Pa. The voltage of G$_2$ is swept from 0 to 1475~V in steps of 25~V, and 50\,000 ion trajectories are simulated per G$_2$ voltage step. The starting time for each ion is randomized uniformly across the radio-frequency period to represent that ions may enter the sheath at any point during the radio-frequency cycle. Each ion trajectory is followed for a total time of 3~$\mu$s, so that the slow ions created by charge exchange have time to reach the collector. The energies of the IEDFs correspond to the motion along the $z$ axis.

With a grid transparency of 50~\%, only one in sixteen ions passes the four grids, and most of the simulated ions would be lost before reaching the collector. To reduce the statistical noise, the trajectories are calculated without losses on the grids, and the number of grid crossings, $N$, of each ion is recorded. Each ion that reaches the collector is then counted as ${P_\text{grid}}^N$ ions, where $P_\text{grid}=0.5$ is the transparency of each grid. An ion that goes directly to the collector has $N=4$. This is equivalent to a simulation where ions are lost on the grids, because in the model a grid either stops the ion or lets it pass without changing its trajectory. The two methods were compared at 5~Pa with G$_2$ at 0~V, using 1.6 million ions and a grid transparency of 50~\%, and the collected fractions agree within approximately 1~\%.

\begin{figure}[htbp]
\centering
\includegraphics[width=0.45\textwidth]{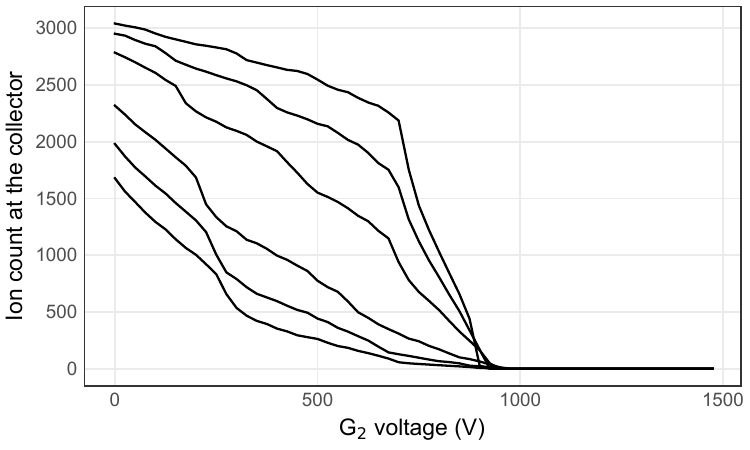}
\caption{Current-voltage curves where the current is represented by the ion count collected at the collector position. The curves from highest ion count value to lowest correspond to pressure settings from 0.5 to 10~Pa. The radio-frequency was set to 13.56~MHz and the grid transparency to 50~\%.}
\label{fig:IVcurve}
\end{figure}

Figure~\ref{fig:IVcurve} shows the current-voltage curve at each pressure. The vertical axis is the ion count at the collector position for a grid transparency of 50~\%. The ion count drops as the pressure is increased.

\begin{figure}[htbp]
\centering
\includegraphics[width=0.45\textwidth]{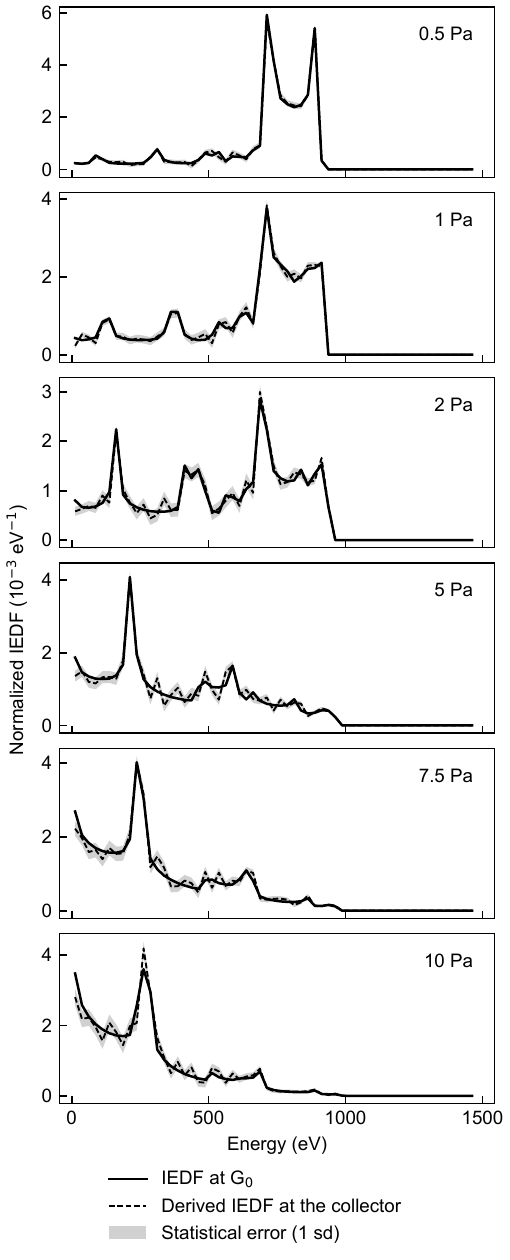}
\caption{Comparison of the ion energy distribution functions for the pressure scan with the 2332 stack. Solid line: IEDF at G$_0$, before ion transport through the RFEA. Dashed line: derived IEDF at the collector, from the first derivative of the current-voltage curves of Figure~\ref{fig:IVcurve}. Grey band: statistical error of the derived IEDF (one standard deviation). Each curve is normalized to unit area, so that the loss of ions inside the RFEA is not shown. The energy step is 25~eV. The radio-frequency was set to 13.56~MHz and the grid transparency to 50~\%.}
\label{fig:PressureScan}
\end{figure}

The first derivative of the ion current is commonly taken as proportional to the ion energy distribution function~\cite{Hutchinson2002}, i.e., to the ion flux per unit energy. Figure~\ref{fig:PressureScan} shows the first derivative of the curves in Figure~\ref{fig:IVcurve}, from lowest pressure setting at the top to highest pressure setting at the bottom. The ion energy distributions derived from the ion counts at the collector in the simulated RFEA for the various pressure settings can be contrasted with the actual ion energy distributions recorded at G$_0$, before the ion transport through the RFEA, which are shown on the same axes. Both distributions are normalized to unit area. The simulations at 0.5 and 10~Pa were repeated for five G$_2$ voltages between 0 and 1000~V using a smaller integration time step for the ion trajectories, $dt=10$~ps, to assess any potential artefact introduced in the simulation by the trajectory integration method, and no significant difference in the collected ion count or in the mean ion energy at G$_0$ was observed (not shown). The derived IEDF at the collector exhibits more noise than the IEDF at G$_0$ due to the nature of the numerical derivative of the collector ion count; i.e., a numerical derivative always amplifies the noise. Here, the difference between neighbouring G$_2$ steps was used to differentiate the collector ion counts. All curves are shown without any smoothing. Still, the main peaks appear at the same energies in both distributions, in agreement with Baloniak et al.~\cite{Baloniak2010}, who argue that collisions inside the RFEA do not falsify the measured ion energies. However, from approximately 2~Pa the derived IEDF underestimates the low-energy part of the distribution. The difference is largest below approximately 50~eV and decreases gradually with the ion energy.

\begin{figure*}[htbp]
\centering
\includegraphics[width=0.9\textwidth]{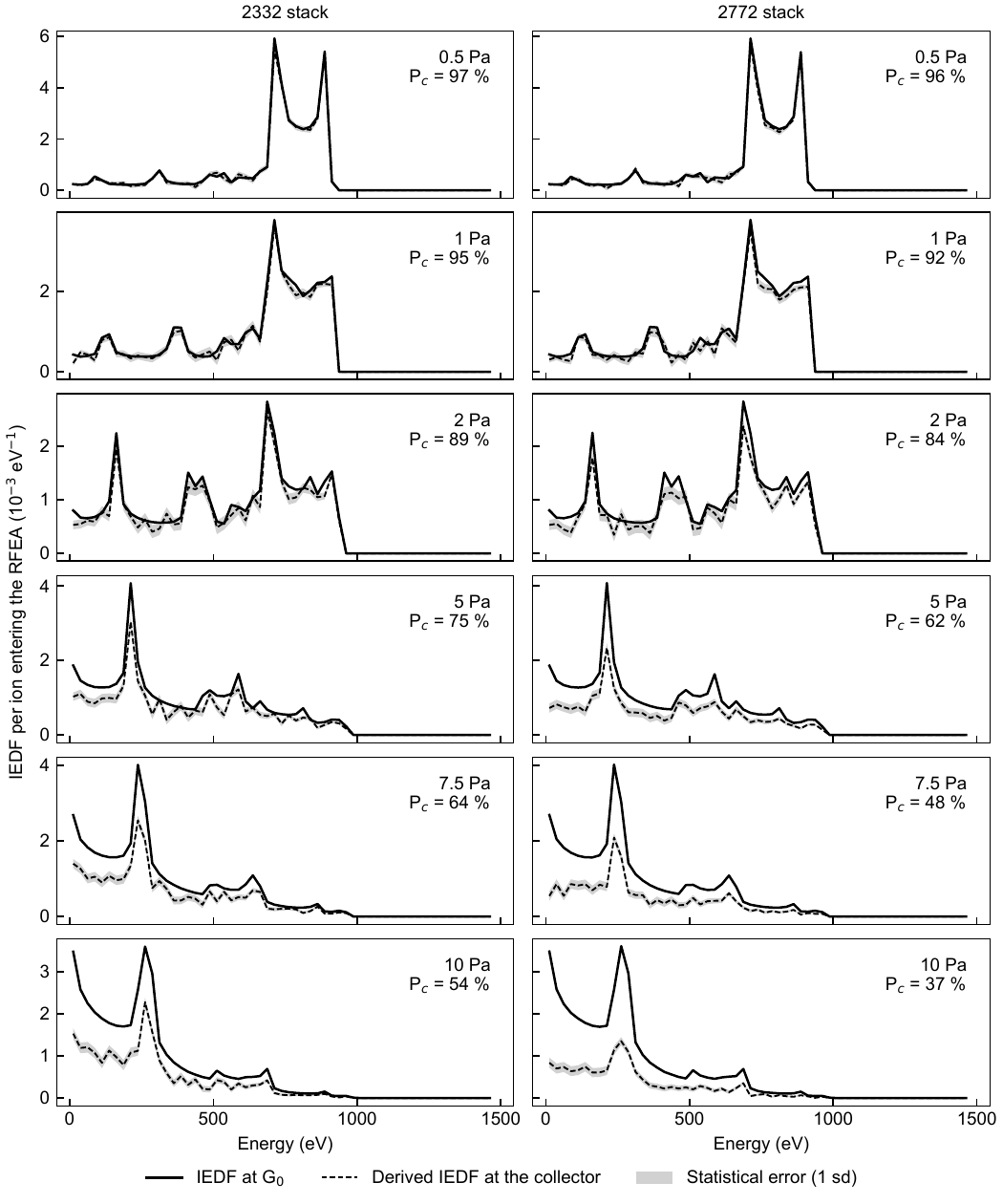}
\caption{Comparison of the ion energy distribution functions for the pressure scan with the 2332 and 2772 stacks. Solid line: IEDF at G$_0$. Dashed line: derived IEDF at the collector, from the difference in ion count between neighbouring G$_2$ steps. Grey band: statistical error of the derived IEDF (one standard deviation). Both curves are given per ion entering the RFEA, and the derived IEDF is corrected for the losses on the four grids. The percentage is the collisional transparency, $P_\text{c}$, and is equal to the area under the dashed line. The vertical scale is the same for both stacks at each pressure. The energy step is 25~eV. The radio-frequency was set to 13.56~MHz and the grid transparency to 50~\%.}
\label{fig:PressureScanCollected}
\end{figure*}

Figure~\ref{fig:PressureScanCollected} shows the comparison for both the 2332 and 2772 stacks, now including the loss of ions inside the RFEA. Both curves are given per ion entering the RFEA, i.e., per ion reaching G$_0$, so the area under the IEDF at G$_0$ is one. The derived IEDF is divided by the fraction of ions that would pass the four grids without collisions, ${P_\text{grid}}^4=1/16$. The area under the derived IEDF is therefore the fraction of ions that reach the collector when G$_2=0$~V, corrected for the losses on the grids. At G$_2=0$~V all the ions that enter the RFEA have enough energy to pass G$_2$, so without collisions this fraction would be 100~\%. The percentage given in each panel is therefore the collisional transparency of the RFEA, $P_\text{c}$, which is discussed in subsection~\ref{sec:PressureTransparency}. The values agree within approximately 1~\% with those in that subsection, which come from separate simulations with more ions.

The collisional transparency drops with pressure, from 97~\% at 0.5~Pa to 54~\% at 10~Pa with the 2332 stack, and from 96~\% to 37~\% with the 2772 stack. More ions are lost in the 2772 stack because the ions travel a longer distance, 1.8~mm instead of 1.0~mm, through the background gas.

Table~\ref{table:IonFate} shows what happens to the ions that enter the RFEA at 5~Pa when G$_2=0$~V, with a grid transparency of 100~\% and 50~\%. With a grid transparency of 100~\% the ions are lost only because of collisions, and the ions that are not collected are trapped inside the RFEA after a charge exchange collision. In this type of collision the fast ion is replaced by a slow ion, which starts almost at rest at the position of the collision and is then accelerated by the local electric field. The potential has two minima inside the RFEA, one at G$_1$ and the other at G$_3$. A slow ion created too close to one of these minima does not have enough energy to leave it, and it is not collected. The difference between the two stacks is mainly due to the ions trapped around G$_1$, which are 18~\% of the ions entering the RFEA with the 2332 stack and 30~\% with the 2772 stack. With a grid transparency of 50~\% most of the ions are lost on a grid before they have a collision, and without collisions only 12.5~\% of the ions that pass G$_0$ would be collected. The percentage of trapped ions is then lower because fewer ions remain after each grid. The trapped ions cross the grid at the potential minimum repeatedly, and most of them are lost on it.

\begin{table}[htbp]
\centering
\caption{Ions entering the RFEA at 5~Pa with G$_2=0$~V, according to what has happened to them at the end of the simulation time of 3~$\mu$s, for a grid transparency of 100~\% and 50~\%. The values are a percentage of the ions that pass G$_0$, from simulations of 100\,000 ions (100~\%) and 1.6 million ions (50~\%) for each stack. An ion is counted as trapped when it does not have enough energy to leave the potential minimum at G$_1$ or G$_3$, even if it is later lost on a grid. The ions in the row ``Lost on a grid, collision'' had a collision but were not trapped.}
\label{table:IonFate}
\begin{tabular}{l|cc|cc}
\hline
Grid transparency            & \multicolumn{2}{c|}{100~\%} & \multicolumn{2}{c}{50~\%} \\
Stack                        & 2332  & 2772  & 2332    & 2772    \\ \hline
Collected, no collision      & 67~\% & 49~\% & 8.4~\%  & 6.1~\%  \\
Collected, collision         & 7~\%  & 13~\% & 0.9~\%  & 1.7~\%  \\
Trapped around G$_1$         & 18~\% & 30~\% & 12.6~\% & 18.4~\% \\
Trapped around G$_3$         & 7~\%  & 8~\%  & 1.1~\%  & 1.3~\%  \\
Lost on a grid, no collision & --    & --    & 75.7~\% & 70.3~\% \\
Lost on a grid, collision    & --    & --    & 1.4~\%  & 2.3~\%  \\ \hline
\end{tabular}
\end{table}

\begin{figure*}[htbp]
\centering
\includegraphics[width=0.9\textwidth]{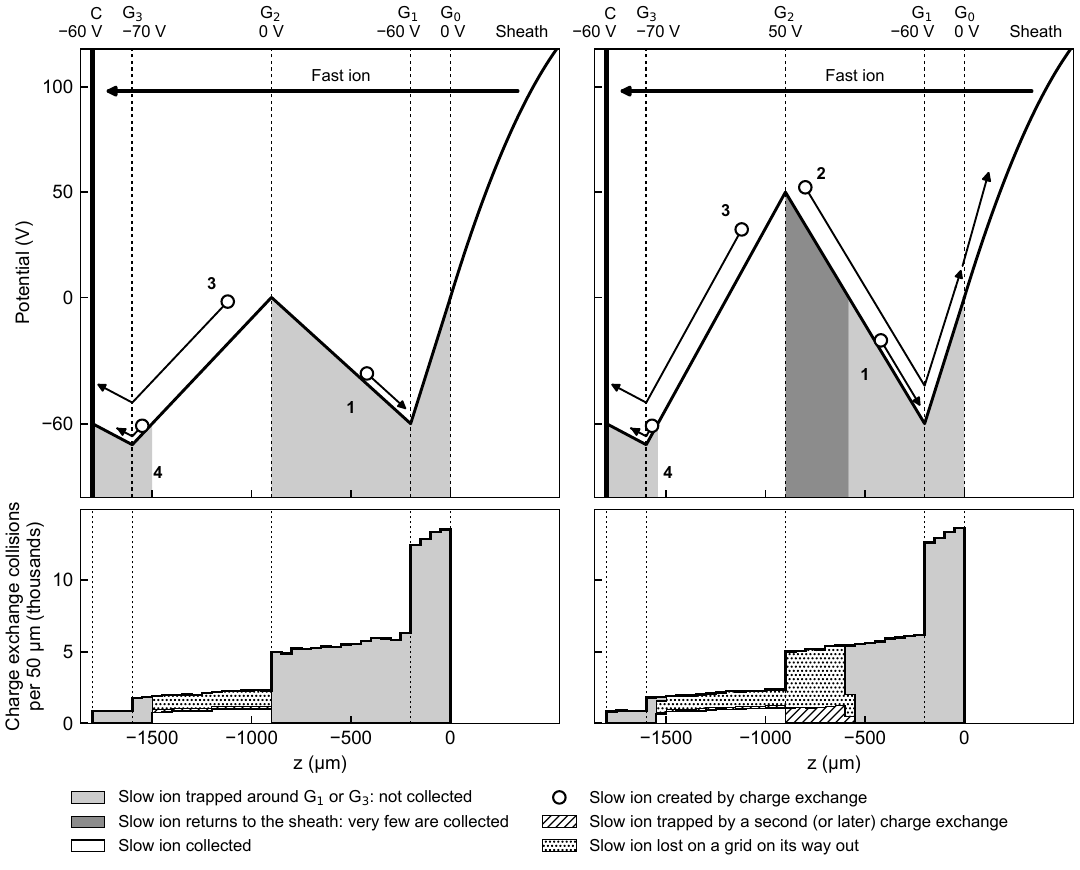}
\caption{Effect of the position of a charge exchange collision inside the RFEA, for the 2772 stack at 5~Pa with G$_2$ at 0~V (left) and 50~V (right). Top: potential between the grids. The circles are examples of slow ions created by charge exchange, and the arrows show their motion; they are drawn above the potential curve for clarity. The numbers are explained in the text. The sheath potential is only a sketch. Bottom: number of charge exchange collisions at each position, from a simulation of 1.6 million ions for each G$_2$ voltage with a grid transparency of 50~\%. White: the ion is collected. Dark grey, in the top plot only: the slow ion can return to the sheath. Dotted: the slow ion could leave the RFEA or reach the collector, but it is lost on a grid. Hatched: as dotted, but the ion is trapped by a second (or later) charge exchange collision. Grey: other ions that are not collected, mostly trapped around G$_1$ or G$_3$. Only the first collision of each ion inside the RFEA is counted, for ions crossing G$_0$ with an energy above 60~eV, i.e., with enough energy to pass G$_2$ in both cases.}
\label{fig:CollisionDiagram}
\end{figure*}

Figure~\ref{fig:CollisionDiagram} shows how the position of the charge exchange collision determines whether the slow ion is collected, for the 2772 stack at 5~Pa. The top plots show the potential inside the RFEA with G$_2$ at 0~V and 50~V. The fast ion moves from right to left, and the circles are examples of slow ions created at four different positions:
\begin{enumerate}
\item Between G$_0$ and G$_2$, where the potential is below that of G$_0$ (0~V). The slow ion is trapped around G$_1$ until it is lost on this grid.
\item Between G$_1$ and G$_2$, where the potential is above that of G$_0$. The slow ion has enough energy to return through G$_0$ to the sheath. The changing sheath potential may then give it enough energy to pass G$_2$ and reach the collector. This is possible only when the G$_2$ voltage is higher than that of G$_0$, and therefore it does not occur with G$_2=0$~V.
\item Between G$_2$ and G$_3$, where the potential is above that of the collector ($-60$~V). The slow ion is accelerated towards G$_3$ and has enough energy to reach the collector.
\item Close to G$_3$, where the potential is below that of the collector. The slow ion is trapped around G$_3$ until it is lost on this grid.
\end{enumerate}
Positions 1, 3 and 4 are as described by Baloniak et al.~\cite{Baloniak2010}, who also give the critical distance after G$_2$ within which the slow ions are collected, $d_c = d_{23}\,(V_{\text{G}_2}-V_{\text{C}})/(V_{\text{G}_2}-V_{\text{G}_3})$, where $d_{23}$ is the distance between G$_2$ and G$_3$. For the 2772 stack this distance is 600~$\mu$m with G$_2=0$~V and 642~$\mu$m with G$_2$ at 50~V, in agreement with the simulation. Position 2 is an additional case, where an ion that has a collision before G$_2$ can still be collected.

The bottom plots of Figure~\ref{fig:CollisionDiagram} show the result of the simulation. The height of the curve is the number of ions that had a charge exchange collision at each position, and the shading shows what happened to them afterwards. The number of collisions drops by half at each grid, because half of the ions are lost there, and it also decreases between the grids because fewer ions remain that have not yet collided. The slow ions are collected (white area) where the potential allows it, i.e., mostly between G$_2$ and G$_3$. Not all the slow ions created there are collected. Approximately half of them are lost on a grid, mostly G$_3$ (dotted area), and some have a second charge exchange collision close to G$_3$ and are then trapped (hatched area). When G$_2$ is raised from 0 to 50~V, the region between G$_2$ and G$_3$ where slow ions are collected extends closer to G$_3$. In addition, the slow ions created just before G$_2$ are no longer trapped by the potential, but nearly all of them are lost on the grids or trapped by a second collision.

The ions collected from position 2 do not make a significant contribution with a grid transparency of 50~\%. An ion that reaches the collector directly crosses the four grids once, i.e., four grid crossings. An ion from position 2 also returns through G$_1$ and G$_0$ to the sheath, and then crosses G$_0$ and G$_1$ again, i.e., at least eight grid crossings. The four additional crossings reduce the contribution of these ions by a factor ${P_\text{grid}}^4$ relative to the ions that reach the collector directly. In the simulations with G$_2$ at 50~V, the ions from position 2 are approximately 2~\% (2332) and 3~\% (2772) of the ions collected when the grid transparency is 100~\%, but only between 0.1 and 0.2~\% when it is 50~\%.

The main peaks of the derived IEDF remain at the same energies as in the IEDF at G$_0$ for both stacks (see Figure~\ref{fig:PressureScanCollected}). However, the IEDF at G$_0$ increases towards zero energy at the higher pressures, whereas in the derived IEDF this increase is much smaller, in particular with the 2772 stack. At 0.5~Pa there is no significant difference apart from the loss of ions given by $P_\text{c}$, and at 1~Pa the difference is comparable to the statistical error. At 5~Pa the derived IEDF contains $64 \pm 3$~\% (2332) and $47 \pm 4$~\% (2772) of the ions that enter the RFEA with an energy below 50~eV, and at 10~Pa $45 \pm 2$~\% and $25 \pm 2$~\%, where the error is one standard deviation. These values are lower than the collisional transparency, which is 75~\% and 62~\% at 5~Pa, and 54~\% and 37~\% at 10~Pa, i.e., the low-energy ions are underestimated more than the rest of the distribution. If the total ion current is calibrated to correct for the collisional transparency, the number of ions below 50~eV at 10~Pa is still underestimated by approximately 17~\% (2332) and 31~\% (2772). Two effects of the collisions contribute to this.

First, the collision cross section is larger at low ion energy (see Figure~\ref{fig:CrossSectionsArgon}), so ions that enter the RFEA with low energy are more likely to be lost before they reach the collector. At 10~Pa with G$_2=0$~V, 50~\% (2332) and 31~\% (2772) of the ions that enter with an energy below 50~eV reach the collector, compared with 54~\% and 37~\% of all the ions.

Second, the collisional transparency depends slightly on the G$_2$ voltage. Raising G$_2$ is expected only to reduce the ion current, because the ions with energy below the G$_2$ voltage are rejected. However, the ions with energy above the G$_2$ voltage are affected in the opposite way: a slightly larger fraction of them reaches the collector as G$_2$ is raised. This is mainly because the region between G$_2$ and G$_3$ from which slow ions are collected (position 3) extends closer to G$_3$ as G$_2$ is raised, as shown in Figure~\ref{fig:CollisionDiagram}. The contribution from position 2 is very small, as discussed above. The additional ions collected partly compensate for the low-energy ions that are rejected. The current-voltage curve is therefore flatter at low G$_2$ voltage than it would be if only the low-energy ions were removed. As the derived IEDF is the slope of this curve, it underestimates the number of ions at low energy. At 10~Pa the two effects are of similar size.

The transparency of the grids also has an effect on the derived IEDF. With a grid transparency of 100~\%, the derived IEDF at 5~Pa contains only $28 \pm 3$~\% (2332) and $17 \pm 4$~\% (2772) of the ions with an energy below 50~eV, compared with 64~\% and 47~\% for a grid transparency of 50~\%. A higher grid transparency therefore does not improve the measurement at low energy. The difference is due to ions that return to the sheath and reach the collector later. Some are the ions from position 2. Others are ions that enter the RFEA with an energy below the G$_2$ voltage and are rejected, but gain enough energy from the changing sheath potential to pass G$_2$ when they enter the RFEA again. With a grid transparency of 100~\% both contribute to the collector current as G$_2$ is raised, but with 50~\% they are nearly all lost on the grids. The rejected ions do not need a collision inside the RFEA, and with a grid transparency of 100~\% the low-energy part is therefore underestimated even at 0.5~Pa.

The ion energy distributions of Figure~\ref{fig:PressureScan} exhibit a series of peaks which are the result of the oscillating plasma sheath and ion collisions with the background gas. More specifically, the sheath modulation, i.e., the time-varying sheath edge and sheath electric field, can shape specific features of the IEDFs~\cite{Wild1991}.

The comparison was repeated for radio-frequencies of 2, 4, 10, 13.56 and 27.12~MHz, at a fixed pressure of 0.5~Pa. The RFEA configuration is the same as in the pressure scan with the 2332 stack, including the maximum voltage across the sheath, $V_0=2000$~V, and the plasma density, $10^{16}$~m$^{-3}$. The voltage of G$_2$ is swept from 0 to 1725~V in steps of 25~V. Again, 50\,000 ion trajectories are simulated per G$_2$ voltage step, and the grid transparency of 50~\% is included in the same way. The starting time for each ion is randomized uniformly across the radio-frequency period and each ion trajectory is followed for a total time of 3~$\mu$s. With G$_2=0$~V, no ions are still in the sheath after this time at any of the radio-frequencies.

\begin{figure}[htbp]
\centering
\includegraphics[width=0.45\textwidth]{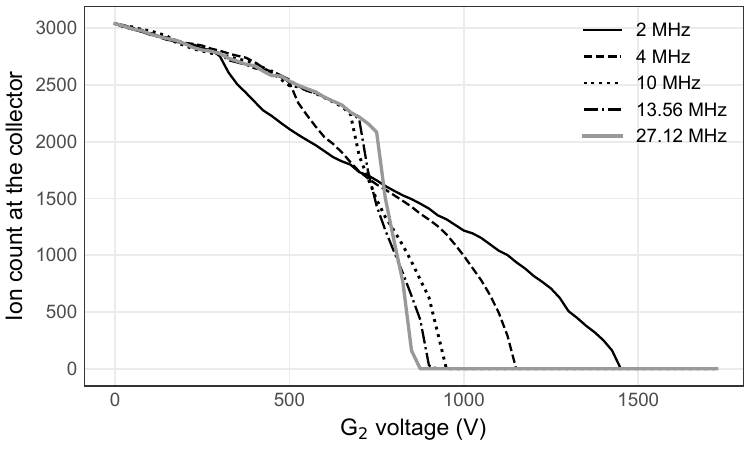}
\caption{Current-voltage curves where the current is represented by the ion count collected at the collector position. The line styles indicate the radio-frequency. The pressure was set to 0.5~Pa and the grid transparency to 50~\%.}
\label{fig:IVcurve_FrequencyScan}
\end{figure}

\begin{figure}[htbp]
\centering
\includegraphics[width=0.45\textwidth]{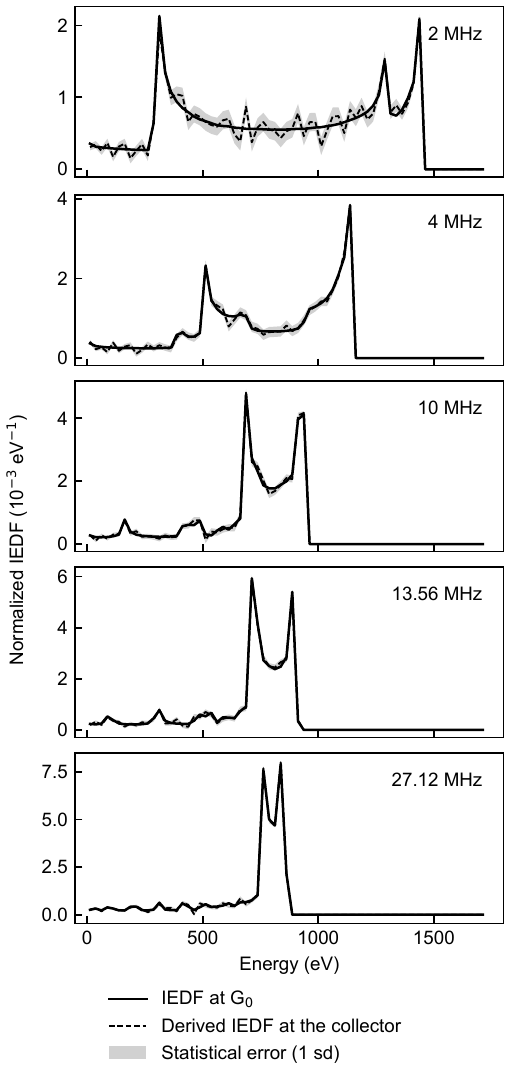}
\caption{Comparison of the ion energy distribution functions for the radio-frequency scan with the 2332 stack. Solid line: IEDF at G$_0$. Dashed line: derived IEDF at the collector, from the difference in ion count between neighbouring G$_2$ steps. Grey band: statistical error of the derived IEDF (one standard deviation). Each curve is normalized to unit area, so that the loss of ions inside the RFEA is not shown. The energy step is 25~eV. The pressure was set to 0.5~Pa and the grid transparency to 50~\%.}
\label{fig:FrequencyScanOverlay}
\end{figure}

Figure~\ref{fig:IVcurve_FrequencyScan} shows the current-voltage curve at each radio-frequency. The vertical axis is the ion count at the collector position. Figure~\ref{fig:FrequencyScanOverlay} shows the derived IEDFs, i.e., the first derivative of the curves in Figure~\ref{fig:IVcurve_FrequencyScan}, and the IEDFs recorded at G$_0$ on the same axes, from the lowest radio-frequency at the top to the highest at the bottom. The two distributions agree within approximately the statistical error at all the radio-frequencies. The distribution functions show a wider energy gap (between the lower-energy peak and the higher-energy peak) as the radio-frequency driving the sheath is reduced~\cite{Lieberman2005}. The lower frequencies have a stronger modulation effect on ions in transit through the sheath. However, there is only a small shift in the average of the energy peaks (midpoint between the two peaks), from approximately 800~eV at 27.12~MHz to 875~eV at 2~MHz. Gahan et al.~\cite{Gahan2008} measured a shift in the opposite direction, to higher energy as the radio-frequency is increased, which they attribute to an increase of the time-averaged sheath voltage; in this work the maximum voltage across the sheath is fixed. The sheath model assumes that the ions respond only to the time-averaged field~\cite{Lieberman1988,Lieberman1989}, i.e., that the radio-frequency is well above the ion plasma frequency, which is approximately 3.3~MHz at the sheath edge. The sheath at 2 and 4~MHz is therefore only an approximation. This does not affect the comparison between the two distributions, because the same ions are used for both. Moreover, everything else being equal, as the radio-frequency is increased the maximum ion energy drops to somewhat less than half the maximum voltage across the sheath; i.e., at 27.12~MHz, a maximum voltage across the sheath of 2~kV accelerates ions up to approximately 0.85~keV.

\subsection{\label{sec:SpaceCharge}Space charge inside the RFEA}
In high-density plasmas, the ion current may be sufficiently high to allow for the build-up of space charge within the RFEA~\cite{Hutchinson2002}. According to Hutchinson~\cite{Hutchinson2002}, the charge build-up is highest between G$_1$ and G$_2$ when most of the ions have just enough energy to reach G$_2$. To calculate the ion density, each ion trajectory is followed for a random time between 0 and 1~$\mu$s. This represents that the ions leave the plasma at different times. The position of each ion at the end of this time is recorded, if it was not collected by a grid or the collector, and the ion density is calculated from these positions. The grid transparency is 50~\%, and the ions collected by the grids do not contribute to the density.

The calculation was made for the 2332 and 2772 stacks, with a maximum voltage across the sheath of 2000~V, a radio-frequency of 13.56~MHz, a pressure of 1~Pa and a G$_2$ voltage of 950~V. The calculation was repeated following the ions for up to 3~$\mu$s, and the ion density inside the RFEA was only 3 to 8~\% higher, which does not change the conclusions of this subsection.

\begin{figure}[htbp]
\centering
\includegraphics[width=0.45\textwidth]{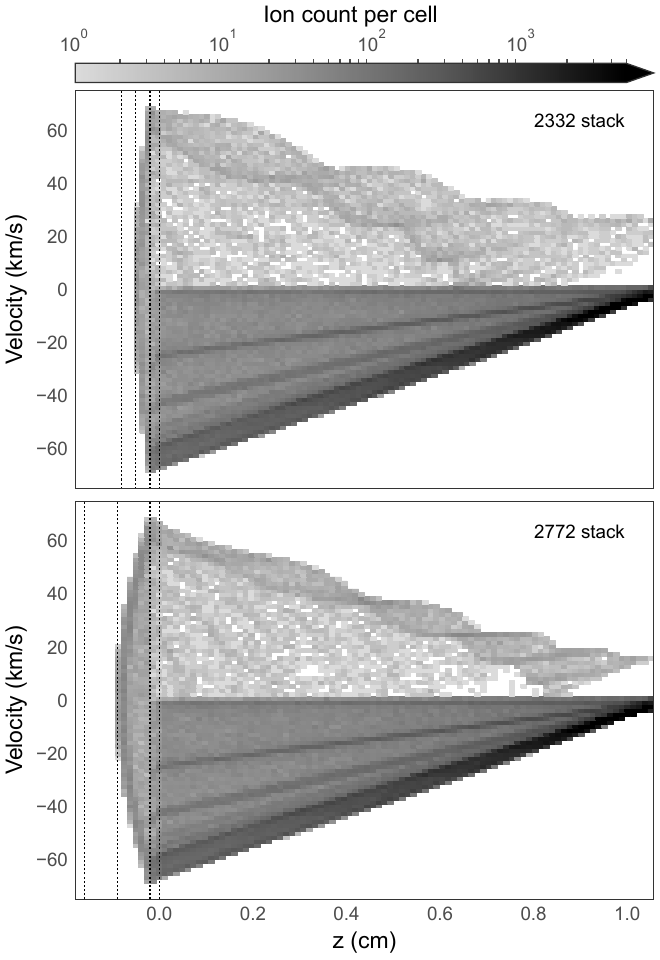}
\caption{Ion phase space density at 1~Pa for the 2332 (top) and 2772 (bottom) stacks, with G$_2$ at 950~V. The grey scale is logarithmic and shows the number of simulated ions in each cell; white cells contain no ions. Ions moving towards the RFEA have a negative velocity. Vertical dashed lines indicate the position of the RFEA grids. The radio-frequency was set to 13.56~MHz and the grid transparency to 50~\%.}
\label{fig:ionPhaseSpace}
\end{figure}

Figure~\ref{fig:ionPhaseSpace} shows the ion phase space for the 2332 and 2772 stacks. The ion counts are shown on a logarithmic scale to accentuate the features of the plot which otherwise would be lost due to the differences in order of magnitude. The figure shows the ion flux across the sheath with ions gaining energy and eventually bouncing off the discriminating grid G$_2$, which was set to 950~V, just above the maximum ion energy (approximately 915~eV) in the energy distribution as seen in the IEDF curve at 1~Pa in Figure~\ref{fig:PressureScan}. The phase space reveals the ion energy distribution structure developing as the ions transit across the sheath. But it also shows that some of the ions that bounce off G$_2$ pass G$_1$ and G$_0$ again and return to the sheath. These ions return to the sheath with high energy. Depending on the phase of the radio-frequency modulation, they may reach the plasma with more kinetic energy than they had when they first entered the sheath with the Bohm velocity.

\begin{figure}[htbp]
\centering
\includegraphics[width=0.45\textwidth]{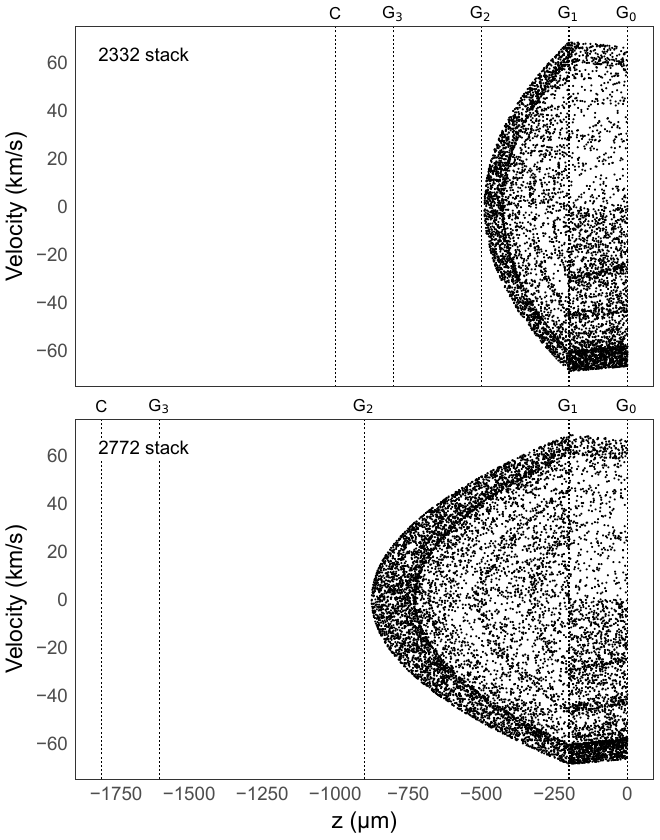}
\caption{Scatter plot of the ion phase space inside the RFEA for the 2332 (top) and 2772 (bottom) stacks, with G$_2$ at 950~V. Each point is one of 10\,000 simulated ions. Vertical dashed lines indicate the position of the RFEA grids and the collector. The pressure was set to 1~Pa, the radio-frequency to 13.56~MHz and the grid transparency to 50~\%.}
\label{fig:RFEAPhaseSpace}
\end{figure}

Figure~\ref{fig:RFEAPhaseSpace} shows scatter plots of the ion phase space inside the RFEA for the 2332 and 2772 stacks. Vertical dashed lines indicate the position of the RFEA grids. The combination of transparency (50~\%) and the setting of the discriminating grid (G$_2=950$~V) results in most ions being limited to the space between grids G$_0$ and G$_1$ first, and then between grids G$_1$ and G$_2$ second. The field between G$_0$ and G$_1$ accelerates the ions towards the collector, while the field between G$_1$ and G$_2$ repels them. No ions make it past G$_2$, because its voltage is above the maximum ion energy. The phase space in both plots shows a small number of ions with lower speed than the main stream of ions. These are ions that experienced a collision.

\begin{figure}[htbp]
\centering
\includegraphics[width=0.45\textwidth]{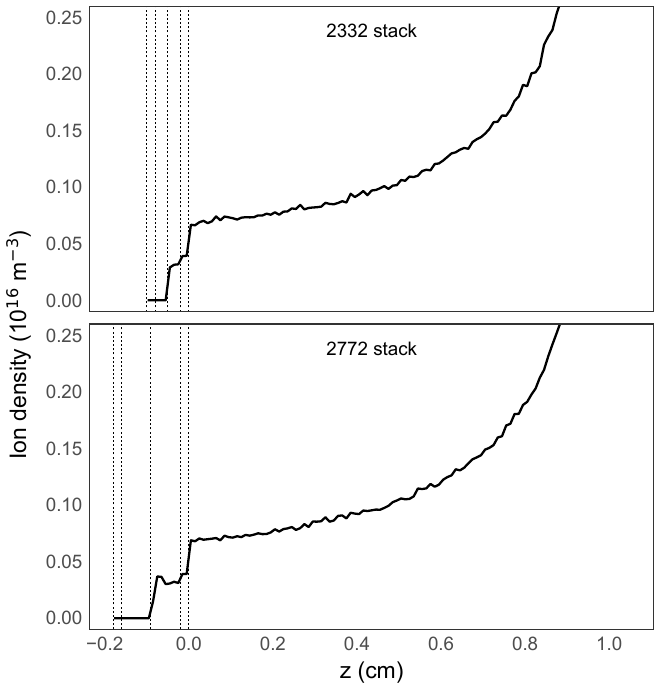}
\caption{Ion density across the RFEA and sheath for the 2332 (top) and 2772 (bottom) stacks, with G$_2$ at 950~V. Vertical dashed lines indicate the position of the RFEA grids and the collector. The pressure was set to 1~Pa, the radio-frequency to 13.56~MHz and the grid transparency to 50~\%.}
\label{fig:ionDensity}
\end{figure}

As in the sheath, when a field accelerates the ions, the ion density decreases with increased velocity to conserve ion current. This is also observed in the ion phase space within the RFEA; for instance, between grids G$_0$ and G$_1$. On the other hand, when the field repels ions, the ion density is maintained across the space as is the case between grids G$_1$ and G$_2$. In fact, the ion density increases slightly near G$_2$ (more visible in the 2772 stack) when this grid is set to discriminate against the ions. The ion density across the sheath and the RFEA space is plotted in Figure~\ref{fig:ionDensity} for the 2332 and 2772 stacks. The plasma density in both cases is $10^{16}$~m$^{-3}$ at the sheath edge. However, in both plots, the vertical axis is limited to $0.25 \times 10^{16}$~m$^{-3}$ to appreciate better the ion density variation within the RFEA. Vertical dashed lines indicate the position of the RFEA grids in both plots.

Hutchinson~\cite{Hutchinson2002} states that the space charge between the grids can change the potential, and that it affects the RFEA operation when the potential between two grids becomes higher than the voltage of both grids. The ions then encounter a higher potential than the one set by the grids, and the ion current is lower than expected. This is a limitation particularly at high plasma density. Note that the ion density at G$_0$ in the simulation results presented here is one order of magnitude lower than the plasma density at the sheath edge.

In the model the charge of the ions does not change the potential inside the RFEA. The potential that the ions would add can be estimated from the ion density of Figure~\ref{fig:ionDensity} with the Poisson equation. For a uniform ion density $n_\text{i}$ between G$_1$ and G$_2$, separated by a distance $d_{12}$, the largest added potential, in the middle of the gap, is
\begin{equation}\label{eq:AddedPotential}
\Delta V = \frac{e n_\text{i} {d_{12}}^2}{8 \epsilon_0}
\end{equation}
With the calculated density profiles, the largest added potential between G$_1$ and G$_2$ is 0.07~V for the 2332 stack and 0.4~V for the 2772 stack. This is negligible compared with the voltage of 1010~V applied between these grids.

The space charge affects the measurement when its electric field at G$_2$ is stronger than the field applied by the grids. The maximum of the potential is then no longer at G$_2$ but in front of it, and it is higher than the G$_2$ voltage. The ions need more energy than indicated by G$_2$ to reach the collector, and the derived IEDF is shifted to lower energy. Two limits can be obtained for the plasma density at the sheath edge, $n_s$, at which this occurs. The ion current density between G$_1$ and G$_2$ is ${P_\text{grid}}^2 \Gamma_0 = {P_\text{grid}}^2 e n_s v_\text{Bohm}$, because the ions have passed two grids. First, when G$_2$ is at a low voltage and the ions pass with an approximately constant speed $v_\text{i}$, the limit is
\begin{equation}\label{eq:SpaceChargePass}
n_s = \frac{2 \epsilon_0 (V_{\text{G}_2}-V_{\text{G}_1}) v_\text{i}}{{P_\text{grid}}^2 e v_\text{Bohm} {d_{12}}^2},
\end{equation}
where $V_{\text{G}_1}$ and $V_{\text{G}_2}$ are the voltages of G$_1$ and G$_2$. The most sensitive setting is G$_2=0$~V, where the difference between them is only 60~V. Second, when the ions are rejected just before G$_2$, the ions moving in both directions contribute to the density, and the limit is given by the Child law with half the current,
\begin{equation}\label{eq:SpaceChargeReject}
n_s = \frac{2 \sqrt{2}}{9} \frac{\epsilon_0}{{P_\text{grid}}^2 e} \frac{{\varepsilon_1}^{3/2}}{{T_e}^{1/2} {d_{12}}^2},
\end{equation}
where $\varepsilon_1$ is the energy of the ions at G$_1$, and both $\varepsilon_1$ and the electron temperature $T_e$ are in eV. This can also be written as a condition for the distance between G$_1$ and G$_2$ in terms of the Debye length at the sheath edge, $\lambda_D$,
\begin{equation}\label{eq:SpaceChargeDebye}
d_{12} < \frac{0.56}{P_\text{grid}} \lambda_D \left( \frac{\varepsilon_1}{T_e} \right)^{3/4}
\end{equation}
This condition has the same form as the one given by Hutchinson~\cite{Hutchinson2002}. Hutchinson considers only the ions moving towards G$_2$ and obtains a factor of 1.02 with the Debye length of the plasma bulk, which is equivalent to 0.79 with the Debye length at the sheath edge. The factor of 0.56 is lower by $\sqrt{2}$ because the rejected ions are also included.
The lower of the two densities is used as the estimate. For a sheath voltage of 2000~V this is equation~\ref{eq:SpaceChargePass}, with $v_\text{i} = 6.5 \times 10^4$~m/s (875~eV), and for 200~V it is equation~\ref{eq:SpaceChargeReject}, with $\varepsilon_1=160$~eV. In both cases the density limit is proportional to $1/{d_{12}}^2$, and it is therefore 5.4 times higher for the 2332 stack ($d_{12}=0.3$~mm) than for the 2772 stack ($d_{12}=0.7$~mm). It is also proportional to $1/{P_\text{grid}}^2$, i.e., grids with a lower transparency reduce the space charge~\cite{Hutchinson2002}.

These expressions assume a constant current and ions with a single energy. In the RFEA the ions arrive in bunches at the radio-frequency and with a distribution of energies. A separate one-dimensional simulation was used to include this, where the ions enter at G$_0$ with the energies and radio-frequency phases given by the model, and the Poisson equation is solved between the grids at every time step. Collisions inside the RFEA are not included. The space charge was considered important when the maximum of the potential exceeded the G$_2$ voltage by more than 1~V at any time during the radio-frequency cycle, or when the collected current changed by more than 5~\%. The results are shown in Table~\ref{table:SpaceCharge}, and they are of the same order of magnitude as the estimate of equations~\ref{eq:SpaceChargePass} and~\ref{eq:SpaceChargeReject}. The estimate is within the range given by the simulation in three of the four cases, and above it for the 2772 stack at 2000~V.

\begin{table}[htbp]
\centering
\caption{Plasma density at the sheath edge, $n_s$, at which the space charge inside the RFEA starts to affect the measurement, at 1~Pa, 13.56~MHz, $T_e=3$~eV and a grid transparency of 50~\%. The estimate is the lower value of equations~\ref{eq:SpaceChargePass} and~\ref{eq:SpaceChargeReject}. The simulation gives the last density without an effect and the first density with an effect. The voltage is the maximum voltage across the sheath.}
\label{table:SpaceCharge}
\begin{tabular}{cc|cc}
\hline
Sheath      & Stack & Estimate          & Simulation \\
voltage (V) &       & (m$^{-3}$)        & (m$^{-3}$) \\ \hline
2000        & 2332  & $7 \times 10^{18}$   & $3 \times 10^{18}$ to $10^{19}$ \\
2000        & 2772  & $1.3 \times 10^{18}$ & $3 \times 10^{17}$ to $10^{18}$ \\
200         & 2332  & $9 \times 10^{17}$   & $3 \times 10^{17}$ to $10^{18}$ \\
200         & 2772  & $1.7 \times 10^{17}$ & $10^{17}$ to $3 \times 10^{17}$ \\ \hline
\end{tabular}
\end{table}

The estimate can also be compared with the measurements of Ochiai et al.~\cite{Ochiai2020} in a helium plasma, with an analyser of three grids. The ions are accelerated by $-150$~V at the second grid and are discriminated by the third grid at a distance of approximately 1~mm. Each grid has a transparency of 47~\%, calculated from the dimensions of the mesh. For $T_e=4$~eV and an ion energy of approximately 160~eV at the second grid, equation~\ref{eq:SpaceChargeReject} gives $n_s = 8 \times 10^{16}$~m$^{-3}$ when the ions are rejected. The limit is twice as high when the ions pass the discriminating grid with little energy left, because the ions then move in one direction only. Assuming that the density in the plasma bulk is 1.6 times the density at the sheath edge, this corresponds to a bulk plasma density of 1.3 to $2.6 \times 10^{17}$~m$^{-3}$. The reduction of the collector current was measured above a threshold between 1 and $3 \times 10^{17}$~m$^{-3}$, which is consistent with the estimate. This is only an approximate comparison, because the ion energy and the ratio between the bulk and sheath edge densities are assumed, and their plasma is magnetized.

The plasma density used in this work, $10^{16}$~m$^{-3}$, is at least ten times lower than any of the values in Table~\ref{table:SpaceCharge}, so the space charge is not expected to affect the results presented here. Space charge becomes important at a lower density when the sheath voltage is low, because slower ions have a higher density for the same current. The values in Table~\ref{table:SpaceCharge} are estimates and not operating limits. At high pressure the slow ions created by charge exchange add to the ion density, and the space charge may become important at a lower density. In addition, the openings of the grid facing the plasma should be smaller than the Debye length to prevent the plasma from extending inside the RFEA~\cite{Gahan2012}. Typical openings~\cite{Gahan2008,Gahan2012} are 18 to 25~$\mu$m. At the plasma density used in this work the Debye length at the sheath edge is 129~$\mu$m and this condition is met. With $T_e=3$~eV, the Debye length is reduced to 25~$\mu$m at a density of approximately $3 \times 10^{17}$~m$^{-3}$, which is comparable to the densities in Table~\ref{table:SpaceCharge}.

\subsection{Collisional transparency}\label{sec:PressureTransparency}
The ion current to the collector in an RFEA can be attenuated mainly by two factors: a geometrical transparency factor, and a collisional transparency factor.

First, each grid in the RFEA has an open area which can be used to estimate a geometrical transparency. Typically, the open area is 50~\%. The geometrical transparency is influenced by variations in the dimensions of the grid openings, the number of openings in each grid, the alignment between grids and lensing effects due to the electric field distortion around the grid surface. As described in subsection~\ref{RFEA}, a transparency is assigned to every grid. The geometrical transparency ($P_\text{g}$) is the fraction of ions that may reach the collector where the impediment is only due to geometrical effects.

Second, even though the spacing between grids is typically small (i.e., of the order of 100~$\mu$m) ion collisions with neutrals may occur even at low pressures. As described before, the dominant collision process is charge exchange which effectively takes away all the energy gained by the ion in the sheath. Therefore, any collisions before the discriminating grid G$_2$ or at a distance after the discriminating grid where the space potential is below the potential of the collector would prevent the ion from reaching the collector~\cite{Baloniak2010}, except for some of the ions that return to the sheath, as shown in Figure~\ref{fig:CollisionDiagram}. The collisional transparency ($P_\text{c}$) is the fraction of ions that may reach the collector where the impediment is only due to ion collisions with the background gas.

The total transparency is the product of the two transparency factors.
\begin{equation}
P_{\text{total}} = P_\text{g} P_\text{c}
\end{equation}

The collisional transparency ($P_\text{c}$) can be estimated from a theoretical approach as follows~\cite{Baloniak2010},
\begin{equation}
P_\text{c} = e^{- (L - d_c) / \lambda_\text{i}},
\end{equation}
where $L$ is the length of the RFEA stack, $d_c$ is the critical distance after G$_2$ within which the slow ions are collected (see subsection~\ref{sec:IEDF}), and $\lambda_\text{i}$ is the ion mean free path. With G$_2=0$~V, $d_c$ is 6/7 of the distance between G$_2$ and G$_3$, i.e., 0.26~mm for the 2332 stack and 0.60~mm for the 2772 stack. The ion mean free path is
\begin{equation}
\lambda_\text{i} = (n_g \sigma)^{-1},
\end{equation}
where $n_g$ is the density of the background gas (in m$^{-3}$), and $\sigma$ is the collision cross section for ion-neutral collisions (in m$^2$). Note that the collision cross section is a function of the ion energy; see subsection~\ref{IonCollision}. However, for the purpose of a simple approximation the cross section can be taken as a constant value. The same approximation is used in the sheath model to account for ion collisions; see equation~\ref{eq:lambda_i}. The gas density can be estimated from the ideal gas law,
\begin{equation}
n_g = \frac{p}{k_B T_g},
\end{equation}
where $p$ is the pressure of the background gas in Pa, $k_B$ is the Boltzmann constant, and $T_g$ is the temperature of the background gas in K. Using this expression for the gas density, the collisional transparency is
\begin{equation}
P_\text{c} = e^{- (L - d_c) \sigma p / (k_B T_g)}
\end{equation}
Alternatively, using equation~\ref{eq:lambda_i}, the collisional transparency can be expressed as
\begin{equation}\label{eq:CollisionalTransparency}
P_\text{c} = e^{- 30 (L - d_c) p / 0.13332237}
\end{equation}
where $L$ and $d_c$ are in m, and $p$ is in Pa. Comparing the last two equations for a gas temperature of 300~K, the collision cross section used in equation~\ref{eq:lambda_i} is $\sigma \approx 93.2 \times 10^{-20}$~m$^2$. However, the cross section data shown in Figure~\ref{fig:CrossSectionsArgon} shows that this value corresponds to ions with energies well below 1~eV. The choice of cross section value in this approximation of the collisional transparency has a strong influence on the result.

\begin{figure}[htbp]
\centering
\includegraphics[width=0.45\textwidth]{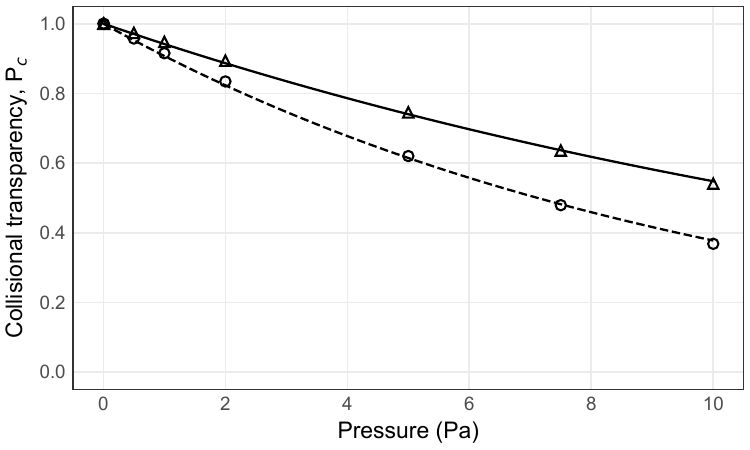}
\caption{Estimated collisional transparency ($P_\text{c}$) as a function of background gas pressure. Triangles: 2332 stack. Circles: 2772 stack. Lines: exponential fits of equations~\ref{eq:fit2332} and~\ref{eq:fit2772}. The data are tabulated in Table~\ref{table:CollisionalTransparency}.}
\label{fig:CollisionalTransparency}
\end{figure}

The pressure scan results can be used to estimate the collisional transparency. The collisional transparency is the number of ions reaching the collector without ion discrimination, i.e., G$_2=0$~V, divided by the number of ions that reached G$_0$, and corrected for the losses on the four grids ($P_\text{g}={P_\text{grid}}^4$). Separate simulations with G$_2=0$~V and 200\,000 ions were used for this estimate, to reduce the statistical error. Figure~\ref{fig:CollisionalTransparency} shows the estimated collisional transparency between 0 and 10~Pa. Note that the collisionless sheath model is used for pressure 0~Pa. The two sheath models do not converge at low pressure. The collisional model assumes that the ion mean free path is much smaller than the sheath, but at 0.01~Pa it is approximately 17 times larger than the sheath. The collisional model is therefore not valid at this pressure, where it overestimates the sheath size and underestimates the discharge current, and the collisionless model is the better description. Lieberman~\cite{Lieberman1989} gives a pressure of approximately 0.4~Pa (3~mTorr) below which the sheath is collisionless. At 0.5~Pa the mean free path is still comparable to the sheath size (Table~\ref{table:CollisionalTransparency}), and the collisional model is an approximation.

Figure~\ref{fig:CollisionalTransparency} shows the results for the 2332 and 2772 stacks. The theoretical collisional transparency of equation~\ref{eq:CollisionalTransparency} strongly underestimates the transparency. The fits given below correspond to the same cross section value for both stacks, $\sigma \approx 33.6 \times 10^{-20}$~m$^2$, which is the charge exchange cross section for ions with an energy of approximately 170~eV. This confirms the critical distance of Baloniak et al.~\cite{Baloniak2010}. If all the collisions were assumed to remove an ion, i.e., with $d_c=0$, the fits would correspond to $24.9 \times 10^{-20}$~m$^2$ (2332) and $22.4 \times 10^{-20}$~m$^2$ (2772), which are different for the two stacks and lower than the charge exchange cross section at any energy in these simulations ($28.7 \times 10^{-20}$~m$^2$ at 1~keV). Baloniak et al.~\cite{Baloniak2010} obtained a larger value from their measurements, $60.6 \times 10^{-20}$~m$^2$, which they describe as an effective cross section for all the collisions inside the RFEA. The mean ion energy at G$_0$ ranges from 690~eV at 0.5~Pa to 260~eV at 10~Pa. As the pressure is increased the mean energy is lowered and the cross section increases; therefore, the transparency drops slightly faster than the exponential decay.

The data shown in Figure~\ref{fig:CollisionalTransparency} are fitted to an exponential decay. The fitted curves, with R$^2 > 0.99$, are
\begin{eqnarray}
P_\text{c:2332} (p) &=& e^{-0.0602 p} \label{eq:fit2332} \\
P_\text{c:2772} (p) &=& e^{-0.0974 p} \label{eq:fit2772}
\end{eqnarray}
where $p$ is in Pa.

\begin{table*}
\centering
\caption{Collisional transparency ($P_\text{c}$), discharge current density, ion mean free path and sheath size as a function of pressure for the 2332 and 2772 stacks. The collisional transparency is plotted in Figure~\ref{fig:CollisionalTransparency}. The collisionless sheath model is used at 0~Pa. The collisional sheath model is not valid at 0.01~Pa, where the ion mean free path is larger than the sheath.}
\label{table:CollisionalTransparency}
\begin{tabular}{c|cc|cccc}
\hline
Pressure (Pa) & \multicolumn{2}{c|}{$P_\text{c}$} & Discharge current density (A/m$^2$) & Ion mean free path (cm) & Sheath size (cm) \\
              & 2332  & 2772 &                                &                      &                \\ \hline
0             & 1.00  & 1.00 & 97.1                           & N/A                  & 1.05           \\ \hline
0.01          & 1.00  & 1.00 & 44.3                           & 44.44                & 2.65           \\
0.5           & 0.97  & 0.96 & 96.9                           & 0.89                 & 1.21           \\
1             & 0.95  & 0.92 & 111.3                          & 0.44                 & 1.06           \\
2             & 0.89  & 0.83 & 127.8                          & 0.22                 & 0.92           \\
5             & 0.75  & 0.62 & 153.5                          & 0.09                 & 0.77           \\
7.5           & 0.64  & 0.48 & 166.5                          & 0.06                 & 0.71           \\
10            & 0.54  & 0.37 & 176.3                          & 0.04                 & 0.67           \\ \hline
\end{tabular}
\end{table*}

\begin{figure}[htbp]
\centering
\includegraphics[width=0.45\textwidth]{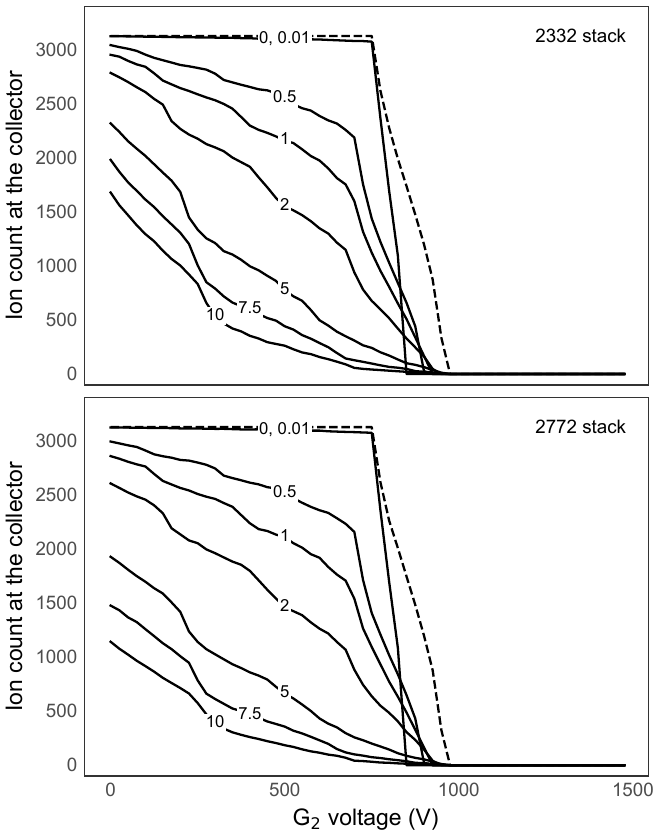}
\caption{Current-voltage curves for the pressure scan with the conditions listed in Table~\ref{table:CollisionalTransparency} for the 2332 (top) and 2772 (bottom) stacks. The numbers on the curves are the pressure in Pa. Dashed line: 0~Pa, with the collisionless sheath model. The radio-frequency was set to 13.56~MHz and the grid transparency to 50~\%.}
\label{fig:IVcurvesStacks}
\end{figure}

\begin{figure*}[htbp]
\centering
\includegraphics[width=0.9\textwidth]{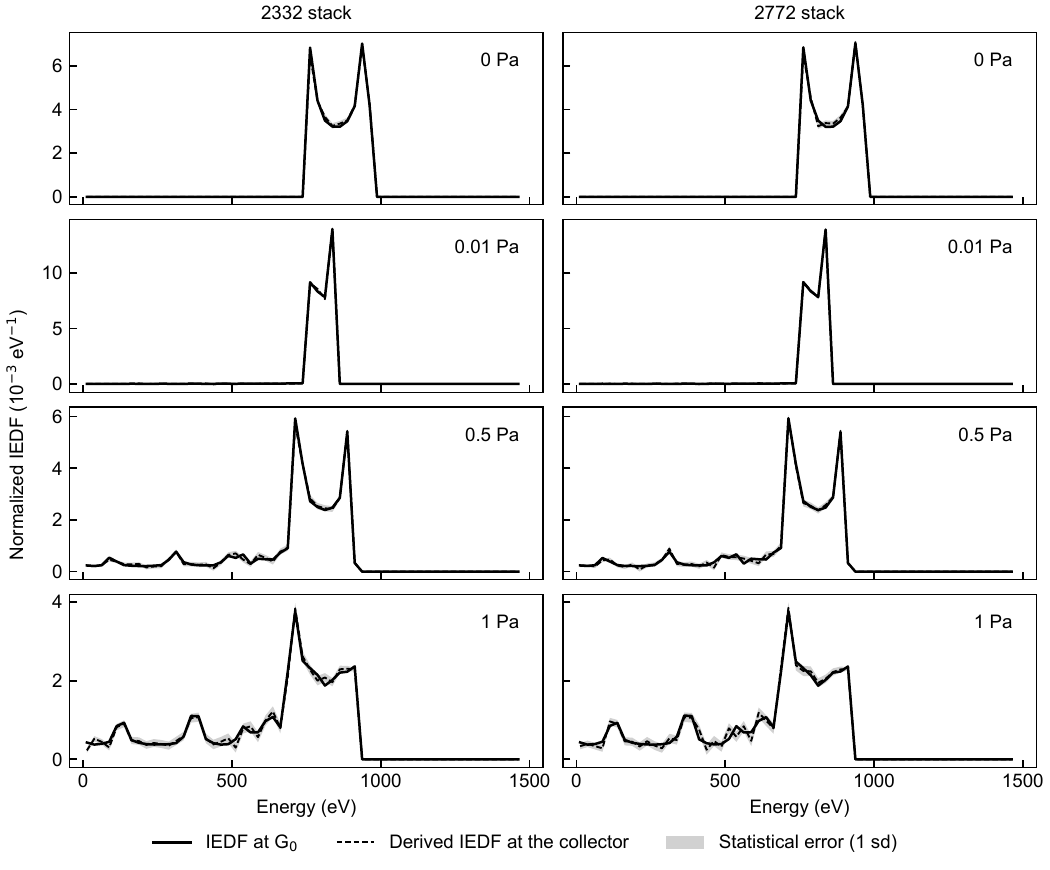}
\caption{Comparison of the ion energy distribution functions at the lowest pressures for the 2332 and 2772 stacks. The collisionless sheath model is used at 0~Pa. Solid line: IEDF at G$_0$. Dashed line: derived IEDF at the collector, from the first derivative of the current-voltage curves of Figure~\ref{fig:IVcurvesStacks}. Grey band: statistical error of the derived IEDF (one standard deviation). Each curve is normalized to unit area, so that the loss of ions inside the RFEA is not shown. The energy step is 25~eV. The radio-frequency was set to 13.56~MHz and the grid transparency to 50~\%.}
\label{fig:PressureScanLow}
\end{figure*}

The sheath size affects the IEDF at low pressure. With the smaller sheath of the collisionless model at 0~Pa, the separation between the ion energy peaks is wider than with the larger sheath given by the collisional model at 0.01~Pa. The IEDF at 0.01~Pa is included only to show this effect, because the collisional model is not valid at this pressure. Figure~\ref{fig:IVcurvesStacks} shows the current-voltage curves for the two stacks at pressures of 0, 0.01, 0.5, 1, 2, 5, 7.5 and 10~Pa. Figure~\ref{fig:PressureScanLow} shows the IEDFs for the two stacks at the lowest pressures, 0, 0.01, 0.5 and 1~Pa; the IEDFs at the higher pressures are shown in Figure~\ref{fig:PressureScanCollected}. When the ions take many radio-frequency periods to cross the sheath, the energy separation in the IEDF peaks is estimated~\cite{Lieberman2005,Gahan2008} as
\begin{equation}
\Delta E = \frac{2 e V_0}{ \pi } \frac{ \tau_\text{rf} }{ \tau_\text{i} },
\end{equation}
where $V_0$ is the maximum voltage across the sheath, $\tau_\text{rf}$ is the radio-frequency period, and $\tau_\text{i}$ is the ion transit time across the sheath. Naturally, a smaller sheath translates to a shorter ion transit time and therefore a larger energy difference $\Delta E$. In other words, the larger the sheath, the longer the ion transit time, and therefore the smaller the peak energy difference. In the collisional model, the lower the pressure, the larger the sheath and therefore the longer the ion transit time and the smaller the peak ion energy difference.

\section{\label{Conclusion}Conclusion}

A one-dimensional model was used to follow argon ions across a plasma sheath and through an RFEA, with elastic and charge exchange collisions along the whole trajectory. The purpose was to verify whether the first derivative of the collector current represents the IEDF at the electrode, and to determine how the pressure, the distance between the grids, the transparency of the grids and the space charge affect the measurement.

The first derivative represents the main features of the IEDF at the electrode. The peaks appear at the same energies at all the pressures studied, and at 0.5~Pa there is no significant difference between the two distributions for radio-frequencies from 2 to 27.12~MHz. However, from approximately 2~Pa the derived IEDF underestimates the low-energy part of the distribution, mainly below approximately 50~eV. At 10~Pa, only 45~\% (2332 stack) and 25~\% (2772 stack) of these ions are represented, compared with 54~\% and 37~\% of all the ions. This additional loss at low energy is not corrected with a calibration of the total ion current. It is caused by the larger cross section at low ion energy, and by slow ions created by charge exchange after G$_2$, which reach the collector in larger numbers as the G$_2$ voltage is raised.

The distance between the grids determines the loss of ions by collisions. The collisional transparency decreases exponentially with pressure, from 0.97 at 0.5~Pa to 0.54 at 10~Pa for the stack with a length of 1.0~mm, and from 0.96 to 0.37 for the stack with a length of 1.8~mm. A larger distance between the grids also increases the error of the IEDF at low energy. Grids with a transparency of 100~\% do not reduce this error. On the contrary, the error is larger than with a transparency of 50~\%, because some of the ions that are rejected by G$_2$, or have a collision before it, return to the sheath and are later collected.

The ion space charge inside the RFEA is negligible at the plasma density used in this work, $10^{16}$~m$^{-3}$. Without collisions inside the RFEA, it becomes important at a density at the sheath edge between $10^{17}$ and $10^{19}$~m$^{-3}$, depending on the sheath voltage and the distance between the grids. The estimate is consistent with a measurement reported in the literature~\cite{Ochiai2020}. A small distance between the grids is an advantage in all the cases studied.

The model represents an ideal RFEA. It does not include the lensing effect of the grids, secondary electrons, or the finite lateral size of the RFEA. The values given here are for argon and for a maximum voltage across the sheath of 2000~V, unless stated otherwise, and the error at low energy is expected to depend on the ion energy, the gas and the dimensions of the RFEA. The low-energy part of an IEDF measured with an RFEA at pressures above approximately 2~Pa should therefore be interpreted with caution.

\renewcommand{\acknowledgmentsname}{Acknowledgements}
\begin{acknowledgments}
Part of this work was developed while the author was working at Impedans Ltd., a company with a commercial RFEA
product, which motivated this research.

\textit{Use of artificial intelligence.} The model and the original code were developed by the author. Claude Code (Anthropic) and Codex (OpenAI) were both used,
under the supervision of the author, to review and correct the code, to write additional parts of it, to manage the
simulations, to organize and analyse the data, to generate the plots, to search the literature, and to draft and edit
parts of the text. These tools were used to reduce the time required for this work and to check it for errors. The author
reviewed the results and the text and takes full responsibility for the content of this publication.
\end{acknowledgments}

\section*{Data availability}
The code of the model, the scripts used to run the simulations and generate the figures, and the data that support the
findings of this work are available from the author upon reasonable request.

\bibliography{references}

\end{document}